\documentclass[a4paper]{cas-sc}

\usepackage[numbers,sort&compress]{natbib}
\usepackage{amsmath,amsfonts}
\usepackage{algorithm}
\usepackage{algorithmic}
\usepackage{array}
\usepackage{subfig}
\usepackage{textcomp}
\usepackage{url}
\usepackage{verbatim}
\usepackage{graphicx}
\usepackage{xcolor}
\usepackage{booktabs}
\usepackage{tabularx}
\usepackage{tikz}
\usetikzlibrary{arrows.meta,positioning,fit,calc}
\usepackage{tcolorbox}
\usepackage{soul}
\usepackage{relsize}
\usepackage{hyperref}
\hypersetup{hidelinks}
\usepackage{longtable}

\definecolor{myblue}{RGB}{12,157,201}
\definecolor{casegray}{RGB}{242,242,242}
\definecolor{caseblue}{RGB}{226,239,255}
\definecolor{casegreen}{RGB}{222,245,226}
\definecolor{caseorange}{RGB}{255,239,219}
\definecolor{casepurple}{RGB}{241,232,255}
\definecolor{caseyellow}{RGB}{255,249,214}

\newtcolorbox{mybox}{
    colback=white,
    colframe=black,
    boxrule=1pt,
    arc=0pt,
    left=8pt,
    right=8pt,
    top=6pt,
    bottom=6pt,
    fontupper=\rmfamily
}

\newtcolorbox{myboxsingle}[1][]{
    colback=white,
    colframe=black,
    boxrule=0.5pt,
    arc=0pt,
    left=8pt,
    right=8pt,
    top=6pt,
    bottom=6pt,
    fontupper=\rmfamily,
    #1
}

\begin{document}
\let\WriteBookmarks\relax
\def\floatpagepagefraction{1}
\def\textpagefraction{.001}

\shorttitle{Expansion Planning for Self-Reliant Multi-Energy Distribution Networks under Uncertain AI Control Residual Risk}
\shortauthors{Liu et~al.}

\title[mode=title]{Expansion Planning for Self-Reliant Multi-Energy Distribution Networks under Uncertain AI Control Residual Risk}

\author[1]{Dong Liu}
\author[1]{Chunjun Huang}
\author[2]{Na Li}
\author[3]{Juan S. Giraldo}
\author[4,5]{Valentin Robu}
\author[2]{Binod Koirala}
\author[1]{Pedro P. Vergara}
\cormark[1]
\ead{P.P.VergaraBarrios@tudelft.nl}

\affiliation[1]{organization={Intelligent Electrical Power Grids Group, Delft University of Technology},
    city={Delft},
    postcode={2628 CD},
    country={The Netherlands}}

\affiliation[2]{organization={Urban Energy Systems Laboratory, Empa, Swiss Federal Laboratories for Materials Science and Technology},
    addressline={Überlandstrasse 129},
    city={Dübendorf},
    postcode={8600},
    country={Switzerland}}
    
\affiliation[3]{organization={Techno-Economic Energy Transition Studies, Netherlands Organisation for Applied Scientific Research},
    city={Delft},
    postcode={2595 DA},
    country={The Netherlands}}
    
\affiliation[4]{organization={Intelligent \& Autonomous Systems Group, Centrum Wiskunde \& Informatica},
    city={Amsterdam},
    postcode={1098 XG},
    country={The Netherlands}}
    
\affiliation[5]{organization={Electrical Energy Systems group},
    addressline={Eindhoven University of Technology}, 
    city={Eindhoven},
    postcode={5612AZ}, 
    country={The Netherlands}}

\cortext[cor1]{Corresponding author}

\begin{abstract}
Growing distributed energy resource (DER) installations and AI control are reshaping future distribution network operation, increasing the need for flexible network topologies and self-reliant local resources. This paper proposes an expansion planning framework for self-reliant multi-energy distribution networks that bridges AI-controlled operation and infrastructure planning through three coupled steps. AI control residual risks are first translated into planning-compatible demand and generation adjustments and security margins. Then, a risk-aware scenario reduction method retains planning-critical scenarios based on local supply deficiency, loading stress, flexibility shortage, and uncertainty, and assigns them objective weights. The retained scenarios and weights drive a two-stage mixed-integer second-order cone programming model, which first screens candidate tie lines by their flexibility contribution and then co-optimizes topology reinforcement and DER expansion under radial operation. Case studies on a modified double IEEE 33-bus network show that topology--DER co-planning reduces upstream grid dependency from 88.1\% to 71.0\%, increases the local supply ratio from 12.3\% to 32.8\%, raises the minimum voltage from 0.894 to 0.910~p.u., and reduces the aggregated voltage violation by 91\%. With dispatchable local resources, upstream dependency falls below 2\% and full self-sufficiency is achieved. Out-of-sample validation on unseen high-risk scenarios shows that plans with dispatchable local resources satisfy all voltage and loading limits, whereas PV/BESS-based expansion retains residual undervoltage, confirming their role in self-reliant planning.
\end{abstract}









\maketitle

\section{Introduction}

The rapid deployment of distributed energy resources~(DERs) and multi-energy technologies is transforming active distribution networks~(ADNs) into locally coordinated and increasingly self-reliant energy systems. As flexible assets multiply, their real-time operation is expected to be increasingly delegated to artificial intelligence~(AI) control, i.e., the control of flexible network assets, such as DERs, storage, and electric vehicle~(EV) chargers, by AI algorithms. Although DER integration supports decarbonization and local energy utilization, high penetration increases congestion risk, voltage violations, and flexibility shortages~\cite{ma2025enhancing,roy2026systematic}. Network expansion planning should therefore move beyond static reinforcement to enhance DER hosting capacity and support flexible management and future AI control. However, conventional methods often treat expansion as a static investment problem, with limited representation of future operating feasibility under multi-energy growth and distributed agent control~\cite{varathan2024review,11096593}. This gap is critical because the realized operation of AI-controlled assets may deviate from the intended operation due to forecasting errors, imperfect response, communication delays, and distributed agent interactions. We refer to these deviations as \textit{AI control residual risks}. Unlike conventional load and renewable generation uncertainty, they originate in the control layer and persist even after control design. Planning models that neglect them may yield economically attractive but operationally fragile plans with insufficient voltage margins, capacity headroom, and local balancing capability~\cite{jia2024uncertainty,cheng2025reinforcement}. This motivates an operation-constrained and self-reliance-oriented topology expansion framework that embeds these risks into planning-compatible margins, reserves, scenario selection, and expansion decisions.

Active distribution network expansion planning (ADNEP) embeds operational impacts, such as voltage security, flexibility, and self-reliance, into planning decisions~\cite{11328050}. Existing studies have addressed line reinforcement~\cite{10365167}, topology reconfiguration~\cite{xia2026enhancing}, transformer upgrading~\cite{10184445}, and uncertainty-aware network expansion~\cite{10694803}, showing a shift from static capacity expansion toward planning-operation co-optimization under DER penetration, demand growth, and operational uncertainty. Coordinated frameworks have further integrated EV charging station siting, line/transformer upgrades, harmonic mitigation, EV scheduling, microgrid coordination, and distributed generation investment~\cite{10907928,6966819}. With transport electrification and multi-energy coupling, recent models also coordinate shared charging stations, data centers, substations, dynamic thermal ratings and heat network storage in ADNs~\cite{10631168,9987655,10102312,10891182}. Beyond asset expansion, multi-stakeholder and market oriented approaches involving distribution system operators~(DSOs), DER owners, aggregators, peer-to-peer trading, and network usage charges have been explored~\cite{9794335,9626653,9917427}. Meanwhile, uncertainty-aware, reliability-oriented, and self-reliance constrained planning methods have considered DER placement, tap settings, reconfiguration, demand response, contingencies, flexible demand, and primary energy supply security~\cite{10005824,pinto2021coordinated,9491987,9591289}. Thus, ADNEP is moving toward a unified paradigm that integrates investment planning, operational feasibility, uncertainty, market coordination, reliability, and resilience.

\begin{table}[!t]
\centering
\begin{minipage}{\textwidth}

\noindent\rule{\textwidth}{0.4pt}
\vspace{-0.9cm}
\section*{Nomenclature}
\vspace{-0.2cm}

{\footnotesize


\noindent\rule{\textwidth}{0.4pt}

\noindent\textbf{Abbreviations}

\vspace{0.5mm}

\begin{tabularx}{\textwidth}{
@{}
>{\raggedright\arraybackslash}p{0.07\textwidth}
>{\raggedright\arraybackslash}X
>{\raggedright\arraybackslash}p{0.08\textwidth}
>{\raggedright\arraybackslash}X
@{}
}
ADN   & Active distribution network
      & ADNEP & Active distribution network expansion planning \\

AI    & Artificial intelligence
      & BESS  & Battery energy storage system \\

BIO   & Bioenergy resource
      & DER   & Distributed energy resource \\

DORI  & Distributed-operation  index
      & DSO   & Distribution system operator \\

EV    & Electric vehicle
      & H$_2$ & Hydrogen-to-power resource \\

HP    & Heat pump
      & MISOCP & Mixed-integer second-order cone programming \\

OOS   & Out-of-sample
      & PV    & Photovoltaic \\

SOC   & State of charge
      &       & \\
\end{tabularx}

\noindent\rule{\textwidth}{0.4pt}

\vspace{1.5mm}


\noindent\textbf{Main Symbols}

\vspace{0.1cm}

\setlength{\tabcolsep}{3pt}

\begin{tabular}{
@{}
>{\raggedright\arraybackslash}p{0.145\textwidth}
>{\raggedright\arraybackslash}p{0.325\textwidth}
@{\hspace{0.03\textwidth}}
>{\raggedright\arraybackslash}p{0.145\textwidth}
>{\raggedright\arraybackslash}p{0.325\textwidth}
@{}
}

\(\mathcal{N}\), \(\mathcal{E}^{0}\)
& Sets of buses and existing branches.
& \(\mathcal{E}^{\mathrm{cand}}\), \(\mathcal{E}^{\mathrm{scr}}\)
& Candidate and screened tie line sets. \\

\(\mathcal{T}\), \(t\)
& Planning horizon and operating interval.
& \(s(t)\), \(m(t)\)
& Retained scenario and month at interval \(t\). \\

\(\mathcal{S}^{\mathrm{red}}\)
& Retained planning critical scenario set.
& \(G_{s,t}\), \({Score}_{s}\)
& Scenario danger indicator and selection score. \\

\(\bar{p}^{\mathrm{unst}}_s\),
\(\overline{Reg}_s\),
\(\bar{\sigma}_s\)
& Scenario level unstable supply, regret, and uncertainty indicators.
& \(\omega^j_{s,m}\), \(\omega^j_t\), \(\bar{\omega}^j\)
& Scenario month, time dependent, and average weights of objective component \(j\). \\

\(p^\mathrm{L}_{i,t}\), \(q^\mathrm{L}_{i,t}\)
& Active and reactive load.
& \(p^\mathrm{G}_{i,t}\), \(q^\mathrm{G}_{i,t}\)
& Active and reactive generation. \\

\(p^\mathrm{L,eff}_{i,t}\),
\(p^\mathrm{G,eff}_{i,t}\)
& Effective load and generation used in the operation model.
& \(\widehat p^\mathrm{L}_{i,t}\),
\(\widehat p^\mathrm{G}_{i,t}\)
& Uncertainty adjusted load and generation profiles. \\

\(p^\mathrm{EV,0}_{i,t}\),
\(p^\mathrm{EV,new}_{i,t}\)
& Existing and newly added EV demand.
& \(p^\mathrm{DER,new}_{i,t}\)
& Generation from newly installed DERs. \\

\(p^{B0,\mathrm{ch}}_{i,t}\),
\(p^{B0,\mathrm{dis}}_{i,t}\)
& Charging and discharging power of existing BESS.
& \(p^{B,\mathrm{new,ch}}_{i,t}\),
\(p^{B,\mathrm{new,dis}}_{i,t}\)
& Charging and discharging power of newly installed BESS. \\

\(P_{e,t}\), \(Q_{e,t}\)
& Branch active and reactive power flows.
& \(\ell_{e,t}\), \(v_{i,t}\)
& Branch current proxy and squared bus voltage. \\

\(y_e\), \(s^b_e\)
& Tie line construction and sectionalizing switch binaries.
& \(z_{e,t}\), \(a_{e,t}\)
& Branch energization and switching state variables. \\

\(p^{r,\mathrm{cap}}_i\), \(u^r_i\)
& Installed capacity and siting binary of resource \(r\).
& \(E^\mathrm{B}_{i,t}\)
& BESS energy state. \\

\(Q^\mathrm{DER}\), \(P^\mathrm{DER}\)
& DER reactive support and aggregated DER capacity.
& \(\zeta^\mathrm{up}\), \(\zeta^\mathrm{bal}\)
& Slack variables for upstream dependency and local balancing targets. \\

\(\rho^\mathrm{up}\), \(\rho^\mathrm{loc}\)
& Upstream dependency and local supply ratios.
& \(L^\mathrm{avg}\), \(L^\mathrm{peak}\)
& Average and peak line loading indicators. \\

\(N^\mathrm{over}\), \(N^{V<0.95}\)
& Counts of overload and undervoltage violations.
& \(V^\mathrm{min}\), \(H^\mathrm{V}\)
& Minimum voltage and voltage magnitude violation duration. \\

\(H^\mathrm{O}\), \(\Delta^V_t\)
& Overload duration and voltage security margin.
& \(C^\mathrm{tie}\), \(C^\mathrm{base}\), \(C^\mathrm{DER}\)
& Tie-line, switch, and DER investment costs. \\

\(C^\mathrm{ope}_{\omega}\),
\(C^\mathrm{load}_{\omega}\)
& Weighted operation and loading stress costs.
& \(d^{v,+}_{i,t}\), \(d^{v,-}_{i,t}\)
& Voltage-deviation auxiliary variables. \\

\(C^\mathrm{peak}\), \(R^\mathrm{flex}\)
& Peak loading penalty and topology flexibility reward.
& \(\Pi_e\), \(\Pi^\mathrm{nk}_e\)
& Flexibility index and sampled \(N\)-\(k\) restoration contribution of candidate tie line \(e\). \\

\(\sigma_t\), \(\delta^V_t\), \(\rho^\mathrm{line}_t\)
& AI-control uncertainty proxy, voltage headroom, and line reserve factor.
& \(p^{H2,\mathrm{pow}}_{s,t}\)
& Dispatchable hydrogen-to-power generation.
\\

\(p^{BIO,g}_{s,t}\), \(p^{B2H}_{s,t}\)
& Gross bioenergy availability and bioenergy feed allocated to hydrogen production.
& \(P^{sur}_{s,t}\), \(p^{B,\mathrm{ch}}_{s,t}\)
& Available electrical surplus and surplus-driven BESS charging power. \\

\(p^{H2,PV}_{s,t}\), \(p^{H2,\mathrm{in}}_{s,t}\)
& PV-surplus-based hydrogen production and total hydrogen inflow.
& & \\

\hline

\end{tabular}

}

\end{minipage}
\end{table}

However, most existing ADNEP studies characterize uncertainty mainly through load, renewable generation, EV demand, market behavior, and contingencies. Although the impact of AI control ultimately appears as deviations in nodal net power, they are endogenous to the algorithm and operating state and correlated across coordinated assets, and thus are not captured by exogenous load and generation scenarios; they remain insufficiently explored. This gap is increasingly important as ADNs evolve toward self-reliant, multi-energy, and locally controllable operation, enabled by local DERs, distributed hydrogen resources~\cite{li2026optimal}, bioenergy generators~\cite{ng2026state}, intelligent measurement infrastructure, local communication, and AI control~\cite{sharma2025lstm}. These technologies improve flexibility, reduce upstream-grid dependence, and defer reinforcement, but require planning to capture multi-energy growth, local autonomy, and the coupling between investment and real-time distributed control. In particular, although AI agents enable fast and scalable coordination, their data-driven policies lack the formal guarantees of model-based control, so even a highly accurate policy may leave residual errors that occasionally produce unreliable actions, especially under communication failures, unseen operating conditions, or high DER induced variability.  This has motivated safe reinforcement learning (RL) and multi-agent RL with grid security constraints, uncertainty awareness, and safety layers~\cite{bui2025critical,yu2025safe,zhou2021multiagent,kou2020safe}, while raising broader concerns over safety, stability, and operator trust~\cite{kiasari2026agentic}. Future ADNEP therefore needs planning compatible models of these risks within operation constrained and uncertainty informed frameworks. Moreover, since uncertainty-aware ADNEP relies on scenarios, scenario generation and selection are equally critical, because statistically representative scenarios may miss rare high stress conditions that trigger congestion, voltage violations, flexibility shortages, and control risks. Classical scenario reduction methods, such as clustering or probability-distance-based reduction~\cite{dupacova2003scenario}, group scenarios by the similarity of their profiles rather than by their consequences for planning. Evaluating these consequences directly would require solving the network operation problem for every candidate scenario and day, which is computationally prohibitive in multi-energy planning. A learning-based surrogate can approximate these consequences in a single batched evaluation and capture seasonal dependencies across the year, enabling consequence-oriented scenario selection and month-dependent objective weighting at tractable cost.

\begin{figure}
    \centering
    \includegraphics[width=0.9\linewidth]{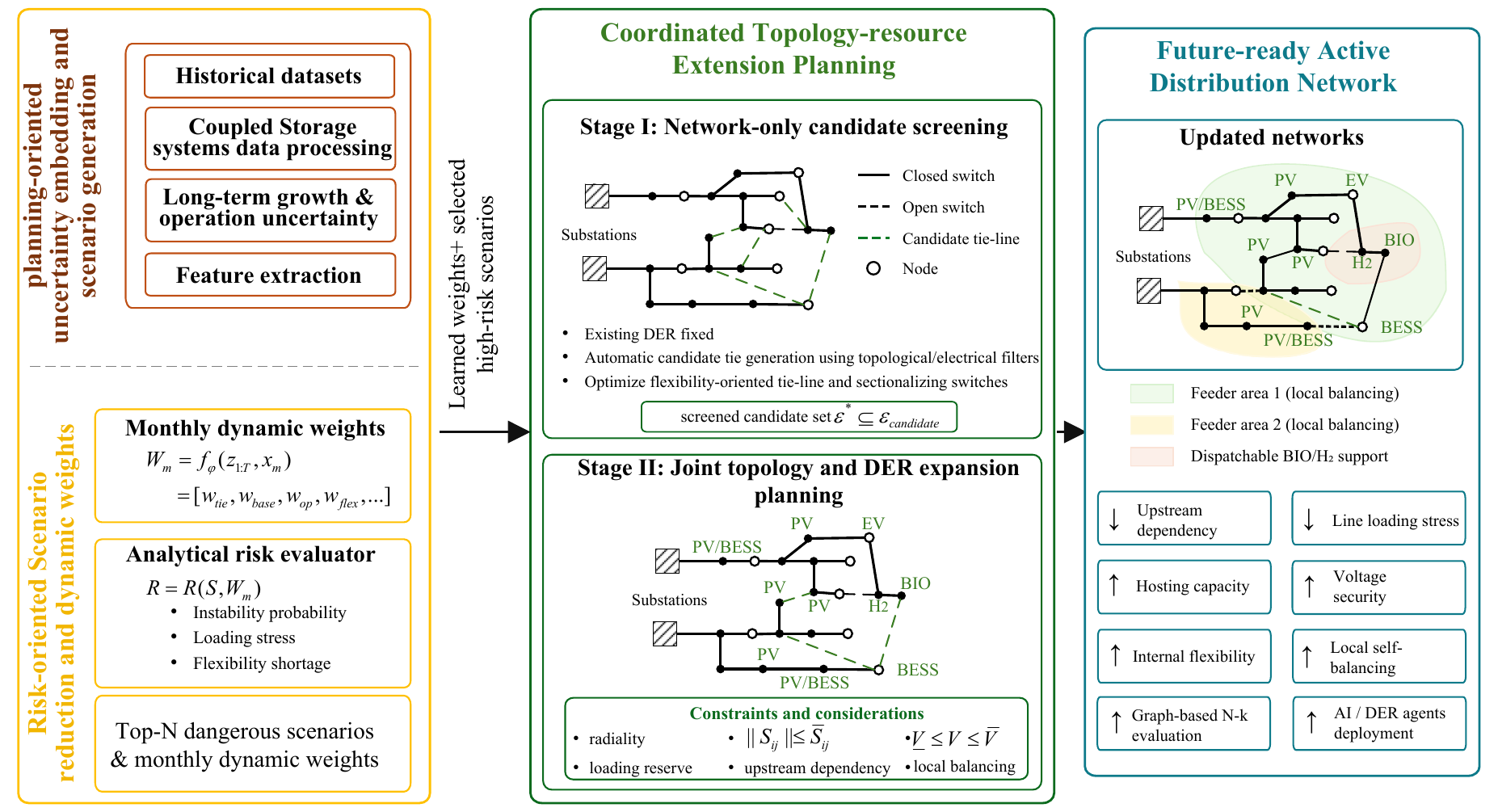}
    \vspace{-0.0cm}
    \caption{Overall framework of the proposed learning-guided future-ready distribution network expansion planning method. In the updated network, shaded regions indicate the feeder areas used for local balancing and the location of dispatchable BIO/H$_2$ support.}
    \label{fig1}
    \vspace{-0.4cm}
\end{figure}

Nevertheless, existing ADNEP studies still face three limitations. First, uncertainty is mainly modeled through exogenous load and generation variations, while AI control residual risks are rarely converted into security margins and reserves, so that expansion plans implicitly assume perfectly coordinated operation. Second, scenarios are typically selected for statistical representativeness and combined with fixed objective weights, potentially missing the high-risk conditions that drive infrastructure needs. Third, network flexibility, such as tie lines and sectionalizing switches, is seldom co-planned with multi-energy local resources under self-reliance requirements, which may lead to conservative reinforcement and high upstream-grid dependency. To address these gaps, the main contributions of this paper are as follows:

\begin{itemize}

\item A self-reliance oriented ADNEP framework is developed for multi-energy distribution networks under AI control, bridging AI controlled operation and infrastructure planning through a single chain of residual risk quantification, risk aware scenario selection, and topology--resource expansion. AI control residual risks are translated into net-load margins, voltage headroom, and line loading reserves within the network constraints, so that expansion decisions no longer assume perfectly coordinated operation.

\item Based on these risk-adjusted conditions, a learning-guided scenario reduction and weighting scheme ranks scenarios by their planning consequences rather than statistical similarity, using a differentiable analytical evaluator that screens all candidate scenarios without solving power flow. It retains planning-critical scenarios with their highest-risk operating day in each month, and a Transformer generates monthly objective weights.

\item A two-stage MISOCP model is formulated on the retained scenarios and weights, in which Stage~I screens candidate tie lines by flexibility contribution and Stage~II co-optimizes topology and local multi-energy resources under radiality, security, and self-reliance constraints. The results show that dispatchable local resources, rather than reconfiguration, are decisive for self-reliance under radial operation.

\end{itemize}

\section{Expansion Planning Framework}
\label{secction2}

The proposed ADNEP framework links future AI control operation with network structure and multi-energy investment decisions. As illustrated in Fig.~\ref{fig1}, the proposed framework consists of three coordinated modules: (i) \emph{planning-oriented uncertainty embedding and scenario generation}, which converts multi-energy growth, component variability, and AI control residual risks into planning-compatible operating conditions and security margins; (ii) \emph{risk aware scenario reduction and dynamic weight generation}, which identifies planning critical operating conditions and generates month-dependent objective weights for the expansion objectives; and (iii) \emph{coordinated topology-resource planning}, which jointly optimizes network reconfiguration assets and local energy resources subject to operational security and self-reliance requirements. The framework therefore focuses on identifying which residual operational risks are material for infrastructure decisions and how these risks should influence the resulting expansion portfolio.
\subsection{Expansion Planning under Prospective Operating Conditions}
\label{subsec}

The proposed expansion planning problem considers an existing multi-energy ADN whose infrastructure must be reinforced to accommodate prospective growth in conventional demand, EV charging, heat pump demand, renewable generation, storage, bioenergy, and hydrogen  based resources. The objective is to determine where additional network flexibility and DERs should be introduced so that the existing system can evolve toward higher self-reliance while maintaining secure operation. In addition to conventional demand and DER variability, prospective operating conditions are affected by AI control residual risks and coordination uncertainty arising from imperfect response, communication delay, forecasting error, and distributed agent interactions. Although these uncertainties originate from system operation, they can alter local power balance, available flexibility, voltage headroom, and branch loading, thereby affecting future network reinforcement and resource-investment requirements. Investment decisions are made once by the DSO for a target planning year, without multi-year staging. AI controllers are not modelled explicitly; their residual deviations are represented by scenario dependent uncertainty intensities that are exogenous to the investment decisions.

The expansion problem distinguishes infrastructure planning decisions from scenario dependent operational decisions. Planning decisions include: (i) network reinforcement through candidate tie lines and controllable sectionalizing switches; (ii) resource expansion through the siting and sizing of PV, BESS, bioenergy, hydrogen-to-power resources, and EV hosting capacity; and (iii) coordinated allocation of network and resource investments to reduce upstream grid dependence and strengthen local supply capability. For each candidate expansion portfolio, operational decisions are optimized under representative high-risk conditions to assess voltage security, branch loading, radiality, flexibility adequacy, and local energy balance. In this way, the proposed ADNEP framework incorporates the operational consequences of prospective conditions into expansion decisions without explicitly reproducing every future short-term control action.

\subsection{Planning-Oriented Scenario Generation with Uncertainty Embedding}
\label{subsec2.1}

Future operating conditions are shaped by two principal sources of uncertainty: the evolution and variability of multi-energy demand and resources, and AI control residual risks and coordination.

\subsubsection{Multi-Energy Scenario Generation}

The first source of uncertainty arises from the long-term growth and temporal variability of multi-energy demand and distributed resources, including bioenergy and hydrogen. A historical profile-based factor-perturbation method is adopted to generate candidate operating scenarios while preserving the chronological, daily, and seasonal characteristics of the original data. Historical profiles of load, PV generation, EV charging demand, heat pump demand, and bioenergy output are denoted by \(p^{L}_{t}\), \(p^{PV}_{t}\), \(p^{EV}_{t}\), \(p^{HP}_{t}\), and \(p^{BIO}_{t}\), respectively. Hydrogen is also explicitly represented, but it is not treated as an independent historical profile. Instead, hydrogen production is derived from PV surplus and bioenergy-to-hydrogen conversion, while the corresponding hydrogen-to-power generation is obtained through a chronological storage and dispatch calculation.

Alternative future conditions are constructed by applying component specific growth factors, time dependent perturbations, and predefined transition pathways to these historical profiles. The considered pathways include conservative growth, balanced transition, accelerated electrification, PV dominant development, and hydrogen storage expansion. They therefore represent different combinations of demand growth, DER penetration, temporal variability, and uncertainty. BESS and hydrogen trajectories are subsequently derived from the perturbed demand and generation profiles rather than generated independently. In particular, BESS charging is linked to local PV and bioenergy surplus, while hydrogen production is supplied by both PV surplus electrolysis and the conversion of a time varying share of the available bioenergy resource. The stored hydrogen can subsequently be converted back into electricity during local power deficits. Accordingly, each scenario is represented by $[
p^{L}_{s,t},p^{PV}_{s,t},p^{EV}_{s,t},p^{HP}_{s,t},
p^{BIO}_{s,t},p^{B2H}_{s,t},
p^{B,\mathrm{ch}}_{s,t},p^{H2}_{s,t},
p^{H2,\mathrm{pow}}_{s,t},\sigma_{s,t}
]$. \(p^{H2}_{s,t}\) denotes the PV surplus based hydrogen-production trajectory, \(p^{B2H}_{s,t}\) denotes the bioenergy contribution to hydrogen production, and \(p^{H2,\mathrm{pow}}_{s,t}\) denotes dispatchable hydrogen-to-power generation.

Potential annual growth is modelled by applying scenario dependent growth and perturbation factors to each historical component profile, subject to a capacity cap:

\begin{equation}
\label{eq1}
X^{k}_{s,t}=
\min\left\{
a^k_{s,t}X^{k,0}_{t},
\;\bar c^k_s Q_{0.95}(X^{k,\mathrm{hist}})
\right\},
\end{equation}
where \(X^{k,0}_{t}\) is the historical baseline, \(a^k_{s,t}\) combines the scenario dependent growth trend and temporal perturbation, \(\bar c^k_s\) is the corresponding cap multiplier, and \(Q_{0.95}(\cdot)\) denotes the historical 95th percentile. This percentile provides a high but non-extreme reference for bounding future extrapolation \cite{Nijhuis2017}.

The gross bioenergy resource is first divided between direct electricity generation and a dedicated bioenergy-to-hydrogen pathway, as formulated \eqref{eq2} and \eqref{eq2.1}.
\begin{align}
\label{eq2}
p^{BIO}_{s,t}
&=
\left(1-\beta^{BIO}_{s,t}\right)p^{BIO,g}_{s,t},\\
\label{eq2.1}
p^{B2H}_{s,t}
&=
\beta^{BIO}_{s,t}p^{BIO,g}_{s,t},
\end{align}
where \(p^{BIO,g}_{s,t}\) is the gross bioenergy availability and
\(\beta^{BIO}_{s,t}\) is a bounded, time varying conversion share.
Therefore, \(p^{BIO}_{s,t}\) represents direct bioenergy based electricity generation, whereas \(p^{B2H}_{s,t}\) represents the
bioenergy feed allocated specifically to hydrogen production.

These surplus allocation relations are used only to generate operating trajectories of existing BESS and hydrogen assets; the capacities and operation of newly installed resources are determined within the MISOCP in Section~\ref{subsec2.3}. After supporting the electricity demand, the remaining electrical surplus from PV and direct bioenergy generation is defined as $P^{sur}_{s,t}$. This electrical surplus is allocated through two separate conversion pathways. One part is used for BESS charging, while another part is supplied to the electrolyzer for electricity based hydrogen production:
\begin{align}
\label{eq3}
P^{sur}_{s,t}
&=
\left[
p^{PV}_{s,t}
+p^{BIO}_{s,t}
-p^{L}_{s,t}
-p^{EV}_{s,t}
-p^{HP}_{s,t}
\right]_{+},
\\
\label{eq4}
p^{B,\mathrm{ch}}_{s,t}
&=
\eta_B \alpha_B P^{sur}_{s,t},
\\
\label{eq555}
p^{H2,PV}_{s,t}
&=
\min\{
\bar p^{H2}_{s,t},
\eta_{\mathrm{el}}\alpha_{H2}P^{sur}_{s,t}
\}.
\end{align}
where \(\eta_B\) and \(\eta_{\mathrm{el}}\) are the BESS-charging and
electrolyzer conversion efficiencies, respectively, and \(\alpha_B\) and
\(\alpha_{H2}\) are the corresponding surplus allocation factors, satisfying
\(\alpha_B+\alpha_{H2}\leq 1\). This condition prevents the same electrical
surplus from being simultaneously assigned to both storage pathways. The operator $[\cdot]_{+}$ enforces nonnegative available surplus.

The total hydrogen inflow subsequently combines the electricity-based and
bioenergy-based production pathways:

\begin{equation}
\label{eq666}
p^{H2,\mathrm{in}}_{s,t}
=
p^{H2,PV}_{s,t}
+
\eta_{B2H}
p^{B2H}_{s,t},
\end{equation}
where \(\eta_{B2H}\) is the bioenergy-to-hydrogen conversion
coefficient. The resulting hydrogen inflow is processed through a chronological storage and dispatch calculation to obtain the dispatchable hydrogen-to-power generation \(p^{H2,\mathrm{pow}}_{s,t}\). 

Accordingly, the model distinguishes three physical energy pathways: direct bioenergy-based electricity generation, surplus-electricity storage through BESS, and hydrogen production from both surplus electricity and the dedicated bioenergy feed.

\subsubsection{AI-Control Risk Embedding}

Beyond conventional demand and DER variability, AI control residual risks can modify the operating conditions under which investments must remain feasible. Communication delay, imperfect response, forecasting error, and distributed agent interactions are therefore incorporated through a planning oriented uncertainty representation rather than by explicitly simulating future control trajectories. A normalized uncertainty intensity is adopted to capture AI control residual risks. Here, $\sigma^{\mathrm{AI}}_{s,t}$ denotes the coordination risk for scenario $s$ and time $t$, and $\sigma_{s,t}$ denotes the aggregate uncertainty intensity for scenario evaluation and planning. The coordination uncertainty is defined as expression \eqref{eq5}.
\begin{equation}
\label{eq5}
\begin{aligned}
\sigma^{\mathrm{AI}}_{s,t}
=&\Big[
(\sigma^{\mathrm{EV}}_{s,t})^2
+(\sigma^{\mathrm{B}}_{s,t})^2
+(\sigma^{\mathrm{PV}}_{s,t})^2
+(\sigma^{\mathrm{H2}}_{s,t})^2
+\eta_d(\sigma^{\mathrm{delay}}_{s,t})^2
\Big]^{1/2}.
\end{aligned}
\end{equation}

The component risks are derived from the reliability of the AI controllers. Let $r^{k}$ denote the nominal reliability of the AI controller for asset type $k\in\{\mathrm{EV},\mathrm{B},\mathrm{PV},\mathrm{H2},\mathrm{delay}\}$, i.e., the probability that it takes the intended action under nominal conditions. Even a highly accurate controller then leaves a residual probability $1-r^{k}$ of an erroneous action, which forms the baseline of the residual risk. Since data-driven controllers degrade under stressed, rare, or previously unseen conditions, this baseline is increased with the asset activity and the operating stress:
\begin{equation}
\label{eq8b}
\sigma^{k}_{s,t}=\min\left\{\left(1-r^{k}\right)+\kappa^{k}x^{k}_{s,t}+\lambda^{k}\psi^{k}_{s,t},\;\bar\sigma^{k}\right\},
\end{equation}
where $x^{k}_{s,t}$ is the normalized activity of the controlled asset, namely the EV charging demand, the absolute BESS power, the PV environmental uncertainty, and the hydrogen conversion power, respectively; $\psi^{k}_{s,t}$ is the normalized operating stress, represented by the net-load ramp for EV and BESS and by the positive net load for PV and hydrogen; and $\kappa^{k}$, $\lambda^{k}$, and $\bar\sigma^{k}$ are sensitivity coefficients and upper bounds. For communication, $\sigma^{\mathrm{delay}}_{s,t}$ is the probability of a delayed action and increases with both the positive net load and the net-load ramp; since it is an occurrence probability rather than a power-deviation intensity, it is down-weighted by $\eta_d$ in \eqref{eq5}. For example, the PV term reflects erroneous curtailment or reactive-power actions, whose likelihood rises with irradiance-driven forecast uncertainty and network loading. All indicators are normalized to $[0,1]$ over each scenario. As large-scale AI control is not yet deployed, these reliabilities and coefficients constitute a parameterized prior rather than measured values; their calibration against observed agent behavior is left for future work.

The root-sum-square form in \eqref{eq5} combines residual errors from separate control loops through their second moments, avoiding the overly conservative linear sum that assumes all loops fail simultaneously and in the same direction. Their dependence is captured through common drivers, as all components increase with net-load ramping and network stress. The expression serves as a normalized proxy rather than a Gaussian assumption, bounded to $[0, 0.45]$.

In addition, PV and bioenergy are affected by environmental and feedstock uncertainty. The aggregate uncertainty intensity is therefore obtained as:
\begin{equation}
\label{eq6}
\begin{aligned}
\sigma_{s,t}
=&~\operatorname{clip}\Big(
\sigma^0_{s,t}
+a_1\sigma^{\mathrm{AI}}_{s,t}
+a_2\sigma^{\mathrm{PV,env}}_{s,t} +a_3\sigma^{\mathrm{BIO,feed}}_{s,t},
~0.01,~0.95
\Big).
\end{aligned}
\end{equation}
where $\sigma^0_{s,t}$ is the baseline uncertainty, $\sigma^{\mathrm{PV,env}}_{s,t}$ is the PV environmental uncertainty, $\sigma^{\mathrm{BIO,feed}}_{s,t}$ is the bioenergy feedstock uncertainty, and $a_1$, $a_2$, and $a_3$ are weighting coefficients. The function $ \text {clip} (\cdot)$ keeps the uncertainty within a normalized range and avoids unrealistically excessive values.

The effective renewable generation profiles are obtained through uncertainty dependent derating:
\begin{align}
\label{eq7}
    \widetilde p^{\mathrm{PV}}_{s,t}=p^{\mathrm{PV}}_{s,t}
\left[1-b_1\sigma_{s,t}-b_2\sigma^{\mathrm{PV,env}}_{s,t}\right]_{+},\\
\label{eq8}
\widetilde p^{\mathrm{BIO}}_{s,t}=p^{\mathrm{BIO}}_{s,t}
\left[1-b_3\sigma_{s,t}-b_4\sigma^{\mathrm{BIO,feed}}_{s,t}\right]_{+}.
\end{align}
where $b_1$--$b_4$ are derating coefficients. This proxy captures residual AI-control risk and component deviations, guiding scenario evaluation, renewable derating, and planning margins toward high-stress periods.

\subsubsection{Uncertainty Mapping for Expansion Planning}
For each selected scenario, component trajectories are mapped to bus level power profiles, and a root sum square margin is built at each bus $i$ and time $t$ for load side deviations from demand growth, flexible response, storage charging, and AI control residual risks:

\begin{equation}
\label{eq9}
\begin{aligned}
\Omega^{\mathrm{L}}_{i,t}
=&\Big[
(u_\mathrm{L}p^{\mathrm{L}}_{i,t})^2
+((u_{\mathrm{EV}}+u_\mathrm{A}\sigma^{\mathrm{AI}}_{t})p^{\mathrm{EV,0}}_{i,t})^2 +((u_{\mathrm{HP}}+u_\mathrm{A}\sigma^{\mathrm{AI}}_{t})p^{\mathrm{HP}}_{i,t})^2+((u_{\mathrm{B,ch}}+u_\mathrm{A}\sigma^{\mathrm{AI}}_{t})p^{\mathrm{B0,ch}}_{i,t})^2
\Big]^{1/2},
\end{aligned}
\end{equation}
where $\Omega^{\mathrm{L}}_{i,t}$ is the load side uncertainty margin. Parameters $u_\mathrm{L}$, $u_{\mathrm{EV}}$, $u_{\mathrm{HP}}$, and $u_{\mathrm{B,ch}}$ denote the relative uncertainty coefficients for baseline load, existing EV charging, heat pump demand, and existing BESS charging, respectively. Coefficient $u_\mathrm{A}$ scales the impact of AI control residual risks, while $\sigma^{\mathrm{AI}}_{t}$ is the time dependent AI-control uncertainty intensity. Variables $p^{\mathrm{L}}_{i,t}$, $p^{\mathrm{EV,0}}_{i,t}$, $p^{\mathrm{HP}}_{i,t}$, and $p^{\mathrm{B0,ch}}_{i,t}$ denote the corresponding bus level baseline load, existing EV charging demand, heat pump demand, and existing BESS charging power contained in the input scenario.

The robust active load $\widehat p^{\mathrm{L}}_{i,t}$ used in the operation model is then obtained by adding a confidence adjusted uncertainty margin to the nominal demand components.
\begin{equation}
\label{eq10}
\widehat p^{\mathrm{L}}_{i,t}
=
p^{\mathrm{L}}_{i,t}
+p^\mathrm{EV,0}_{i,t}
+p^\mathrm{HP}_{i,t}
+p^{\mathrm{B0,ch}}_{i,t}
+z_{\alpha}\Omega^\mathrm{L}_{i,t},
\end{equation}
where $z_{\alpha}$ is the confidence coefficient used to scale the uncertainty margin. A larger $z_{\alpha}$ leads to a more conservative effective load representation.

Similarly, renewable and dispatchable generation $\widehat p^\mathrm{G}_{i,t}$ are conservatively derated to avoid overestimating local supply availability under component level and control induced deviations.
\begin{equation}
\label{eq11}
\widehat p^\mathrm{G}_{i,t}=\left[
p^\mathrm{PV}_{i,t}
+p^\mathrm{BIO}_{i,t}
+p^{\mathrm{H2,pow}}_{i,t}
+p^\mathrm{B0,dis}_{i,t}
-z_{\alpha}\Omega^\mathrm{G}_{i,t}
\right]_{+},
\end{equation}
where $\widehat p^\mathrm{G}_{i,t}$ is the derated available generation, and $p^\mathrm{PV}_{i,t}$, $p^\mathrm{BIO}_{i,t}$, $p^{\mathrm{H2,pow}}_{i,t}$, and $p^\mathrm{B0,dis}_{i,t}$ denote bus level existing PV generation, bioenergy generation, hydrogen-to-power output, and existing BESS discharging power contained in the input scenario, respectively. Newly installed BESS discharging is not included in $\widehat p^\mathrm{G}_{i,t}$; it is introduced separately through $p^\mathrm{DER,new}_{i,t}$ in \eqref{eq14}.  

The generation side uncertainty margin is defined as:
\begin{equation}
\label{eq12}
\begin{aligned}
\Omega^\mathrm{G}_{i,t}
=&\Big[
((v_\mathrm{PV}+\sigma^\mathrm{PV,env}_{t}+v_A\sigma^\mathrm{AI}_{t})p^\mathrm{PV}_{i,t})^2 +((v_\mathrm{BIO}+\sigma^\mathrm{BIO,feed}_{t}+v_A\sigma^\mathrm{AI}_{t})p^\mathrm{BIO}_{i,t})^2 \\
& \hspace{4.5cm}+((v_\mathrm{H2}+v_\mathrm{A}\sigma^\mathrm{AI}_{t})p^{\mathrm{H2,pow}}_{i,t})^2
+(v_\mathrm{B} p^\mathrm{B0,dis}_{i,t})^2
\Big]^{1/2},
\end{aligned}
\end{equation}
where $\Omega^\mathrm{G}_{i,t}$ denotes the generation side uncertainty margin. The coefficients $v_\mathrm{PV}$, $v_\mathrm{BIO}$, $v_\mathrm{H2}$, and $v_\mathrm{B}$ represent the relative uncertainty levels of PV generation, bioenergy generation, hydrogen dispatch, and existing BESS discharging, respectively. The terms $\sigma^\mathrm{PV,env}_{t}$ and $\sigma^\mathrm{BIO,feed}_{t}$ represent PV environmental uncertainty and bioenergy feedstock uncertainty, while $v_\mathrm{A}$ scales the contribution of AI control residual risks to generation side deviations.

The corresponding effective quantities used in the operation model are:
\begin{align}
\label{eq13}
&p^\mathrm{L,eff}_{i,t}=\widehat p^\mathrm{L}_{i,t}
+p^{\mathrm{EV,new}}_{i,t}
+p^{\mathrm{B,new,ch}}_{i,t},\\
\label{eq14}
&p^\mathrm{G,eff}_{i,t}=\widehat p^\mathrm{G}_{i,t}
+p^\mathrm{DER,new}_{i,t},
\end{align}
where $p^\mathrm{L,eff}_{i,t}$ and $p^\mathrm{G,eff}_{i,t}$ are the effective active load and effective available generation used in the MISOCP operation constraints. The term $p^\mathrm{EV,new}_{i,t}$ is the additional EV demand induced by newly hosted EV capacity when this option is enabled, $p^{\mathrm{B,new,ch}}_{i,t}$ is the charging power of newly installed BESS, and $p^\mathrm{DER,new}_{i,t}$ represents the decision dependent generation from newly installed DERs. This separation avoids double counting: existing BESS discharge appears only in $\widehat p^\mathrm{G}_{i,t}$, whereas new BESS discharge appears only in $p^\mathrm{DER,new}_{i,t}$. 

This formulation maps PV, bioenergy, hydrogen, BESS, and AI control residual risks into effective load and generation margins, while the same uncertainty information is used to define conservative voltage and branch capacity limits. These quantities provide a tractable representation of component and control induced deviations without requiring full stochastic programming.

The generated multi-energy scenarios and their associated uncertainty levels form the candidate set for the risk aware scenario reduction and dynamic objective weight generation in Section~\ref{subsec2.2}. The corresponding effective load, generation, and security margins are retained for the coordinated topology-resource expansion model. After scenario reduction, the planning critical scenarios and their associated uncertainty adjusted quantities are carried forward to the final expansion stage.

\subsection{Risk Aware Scenario Reduction}
\label{subsec2.2}

The uncertainty adjusted scenarios generated in Section~\ref{subsec2.1} may still contain a large number of operating conditions with substantially different implications for expansion decisions. Retaining scenarios solely according to statistical representativeness can overlook infrequent but planning critical conditions associated with weak local supply, network congestion, insufficient flexibility, or elevated AI control residual risks. To preserve these conditions, a risk aware scenario reduction scheme is introduced, combined with dynamic weight generation. The resulting outputs are a reduced set of planning critical scenarios and a set of adaptive planning weights that characterize their relative importance under changing multi-energy operating conditions.

For scenario reduction, annual trajectories are first represented by physics-informed daily tokens that retain net load levels, ramping characteristics, peak conditions, DER availability, and uncertainty information. All candidate scenarios are then evaluated according to their downstream planning consequence rather than statistical similarity alone. To keep this evaluation tractable, no power flow is solved at this stage. In this paper, a differentiable analytical evaluator (Appendix~\ref{app:learning}) computes system-level proxies of local balancing mismatch, loading stress, and topology risk for all scenarios and days in a single batched pass. Network power flow, voltage, and line-loading constraints are enforced only for the retained scenarios in the MISOCP, and the ranking is further checked by out-of-sample validation in Section~\ref{subsubsec3.5}. An instability signal \(p^\mathrm{unst}_{s,t}\) and a planning stress measure \(f_{s,t}\) are used to characterize the combined effects of local supply deficiency, loading stress, flexibility shortage, and uncertainty. The corresponding time level danger and scenario level regret indicators are $G_{s,t}$ and $\overline{Reg}_{s}$.
\begin{align}
G_{s,t}
&= \alpha_{1}p^\mathrm{unst}_{s,t}
+ \alpha_{2}\frac{Reg_{s,t}}{\max_{s,t}Reg_{s,t}+\varepsilon}
+ \alpha_{3}\frac{\sigma_{s,t}}{\max_{s,t}\sigma_{s,t}+\varepsilon}
+ \alpha_{4}\frac{\sigma^{\mathrm{AI}}_{s,t}}{\max_{s,t}\sigma^{\mathrm{AI}}_{s,t}+\varepsilon},
\label{eq23}
\\
\overline{Reg}_{s}
&= \frac{1}{T}\sum_{t=1}^{T}Reg_{s,t},
\qquad Reg_{s,t}=f_{s,t}-\min_{t'}f_{s,t'}.
\label{eq24}
\end{align}

The overall scenario score ${Score}_{s}$ further integrates worst period danger, mean instability, regret, and uncertainty.
\begin{align}
\label{eq25}
{Score}_{s} &=
\beta_{1}\frac{\max_{t}G_{s,t}}{\max_{s}\max_{t}G_{s,t}+\varepsilon}
+\beta_{2}\frac{\bar{p}^\mathrm{unst}_{s}}{\max_{s}\bar{p}^\mathrm{unst}_{s}+\varepsilon}
+\beta_{3}\frac{\overline{Reg}_{s}}{\max_{s}\overline{Reg}_{s}+\varepsilon}
+\beta_{4}\frac{\bar{\sigma}_{s}}{\max_{s}\bar{\sigma}_{s}+\varepsilon}
+\beta_{5}\frac{\bar{\sigma}^{\mathrm{AI}}_{s}}{\max_{s}\bar{\sigma}^{\mathrm{AI}}_{s}+\varepsilon}.
\end{align}
where $t$ indexes daily periods, and $\alpha_k \geq 0$ and $\beta_k \geq 0$ are weighting coefficients satisfying $\sum_k \alpha_k = 1$ and $\sum_k \beta_k = 1$. The weights are chosen to prioritize supply instability and planning regret, which directly reflect infrastructure inadequacy, while the uncertainty terms refine rather than dominate the ranking. In \eqref{eq25}, the worst period danger is assigned the largest weight, since expansion plans must remain feasible under the most critical operating periods.

\begin{figure}
    \centering
    \includegraphics[width=0.6\linewidth]{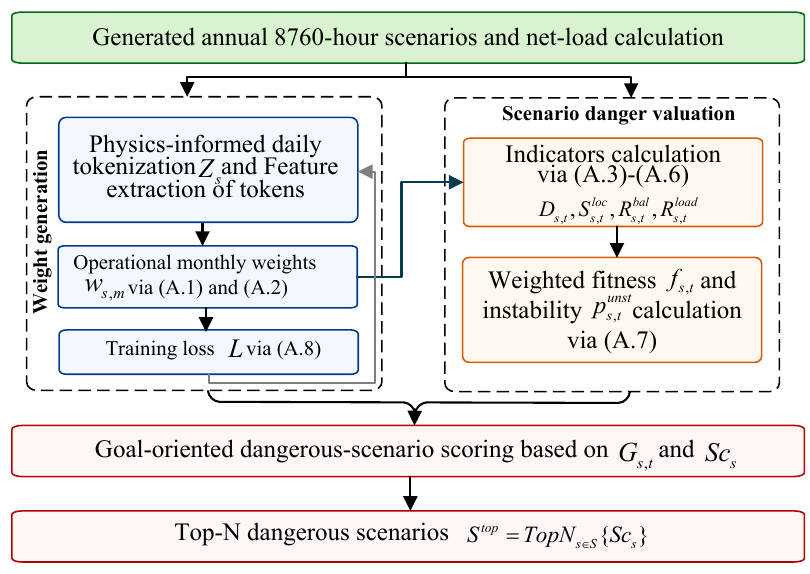}
    \vspace{-0.2cm}
    \caption{Framework of goal oriented scenario reduction and dynamic weight learning for downstream MISOCP planning.}
\label{fig2}
\vspace{-0.4cm}
\end{figure}

According to \eqref{eq23}--\eqref{eq25}, scenarios with larger consequences for supply adequacy, network security, flexibility, or uncertainty receive higher priority. The highest ranked scenarios are retained to form the reduced scenario set \(\mathcal{S}^{\mathrm{red}}\), so that the reduced representation preserves conditions that are most relevant to infrastructure expansion rather than only statistically typical operating patterns.

In parallel with scenario reduction, dynamic objective weights are generated to adapt the multi-objective expansion formulation to changing multi-energy operating conditions. The learning module maps the temporal and operational characteristics of historical and prospective profiles into scenario and month dependent weights associated with tie line investment, sectionalizing switch investment, operating cost, loading stress, and topology flexibility. These weights do not determine the importance of individual scenarios but adapt the relative emphasis among competing expansion objectives. The detailed learning architecture, token construction, and training formulation are provided in Appendix~\ref{app:learning}, while the overall relationship between risk aware scenario reduction and dynamic objective weight generation is illustrated in Fig.~\ref{fig2}.

The two outputs of this stage are therefore represented by $(\mathcal{S}^{\mathrm{red}}, \boldsymbol{\omega}^{\mathrm{dyn}})$. $\mathcal{S}^{\mathrm{red}}$ denotes the retained planning critical scenario set, while $\boldsymbol{\omega}^{\mathrm{dyn}}$ collectively denotes the dynamically generated multi-objective weights for coordinated expansion planning. The former determines which high-risk operating conditions are explicitly considered, whereas the latter determines how the competing investment, operation, loading, and flexibility objectives are balanced under those conditions. Thus, they provide the scenario basis and adaptive objective preferences for the coordinated topology-resource expansion model developed in Section~\ref{subsec2.3}.

For downstream MISOCP planning, the retained scenario trajectories are assembled into a unified set of planning time intervals rather than represented by an additional scenario index. Each flattened interval \(t\in\mathcal{T}\) is associated with an originating retained scenario \(s(t)\) and calendar month \(m(t)\), and inherits the corresponding monthly objective weights as \(\omega^j_t=\omega^j_{s(t),m(t)}\), \(j\in\{\mathrm{tie},\mathrm{base},\mathrm{ope},\mathrm{load},\mathrm{flex}\}\). The average weights \(\bar{\omega}^j\) used for investment and topology flexibility terms are computed over this flattened planning horizon set.

\subsection{Coordinated Topology-Resource Expansion Planning}
\label{subsec2.3}

The planning critical scenario set and objective weights obtained in Section~\ref{subsec2.2} are incorporated into a two-stage model for coordinated network reinforcement and local multi-energy resource expansion. The retained scenarios are embedded through the flattened planning horizon \(\mathcal{T}\), where each \(t\) represents a scenario time operating point, and the associated weights adapt the relative emphasis among the five expansion objectives. Stage~I screens tie line candidates by their reconfiguration capability, inter feeder support, and restoration contribution, and Stage~II jointly determines the final topology, DER siting and sizing, and scenario dependent operation under security and self-reliance requirements. Newly installed bioenergy and hydrogen-to-power units are modelled as firm sources that supply output at their capacity factors, with any surplus spilled. Stage~II is a mixed-integer second-order cone program (MISOCP): binary variables $y_e$, $s^\mathrm{b}_e$, $z_{e,t}$, and $u^r_i$ represent topology and siting decisions, network operation follows the linearized DistFlow model, and the only nonlinear constraint is the convex apparent-power cone \eqref{eq43}, which captures the circular thermal limit without linearization. Stage~I replaces \eqref{eq43} with linear power bounds and is thus a mixed-integer linear program. Standard network, DER, and storage constraints are provided in Appendix~\ref{app:operation}.

\subsubsection{Topology Reinforcement and Candidate Screening}

Stage I identifies a compact set of candidate tie lines and controllable sectionalizing switches that can enhance the flexibility of the existing network, thereby reducing the search space of the subsequent Stage-II optimization. DER expansion is excluded at this stage so that candidate topology investments can be evaluated independently according to their network level contribution. The Stage-I objective is formulated in \eqref{eq26}. Radiality is enforced at every operating point through a spanning-forest formulation detailed in Appendix~\ref{app:operation}. Detailed construction and switching cardinality constraints are provided in Appendix~\ref{app:operation}.
\begin{equation}
\label{eq26}
\min \mathcal{J}^{I}
=
\bar{\omega}^\mathrm{tie}C^\mathrm{tie}
+
\bar{\omega}^\mathrm{base}C^\mathrm{base}
+
C^\mathrm{ope}_{\omega}
+
C^\mathrm{load}_{\omega}
+
C^\mathrm{peak}
-
\bar{\omega}^\mathrm{flex}R^\mathrm{flex}.
\end{equation}

The operation and loading terms are aggregated using the
corresponding time dependent weights:
\begin{align}
C^\mathrm{ope}_{\omega} &= \frac{1}{|\mathcal{T}|}\sum_{t\in\mathcal{T}}\omega^\mathrm{ope}_{t} C^\mathrm{ope}_{t},
\\
C^\mathrm{load}_{\omega} &= \frac{1}{|\mathcal{T}|}\sum_{t\in\mathcal{T}}\omega^\mathrm{load}_{t} C^\mathrm{load}_{t}.
\end{align}

where \(C^\mathrm{ope}_{t}\) and \(C^\mathrm{load}_{t}\) denote the unweighted time level operation and loading stress costs, respectively, as defined in Appendix~\ref{app:operation}.

The Stage-I objective adopts the same five dimensional dynamic weighting structure as Stage II, covering tie line investment, sectionalizing switch investment, operation, average loading stress, and topology flexibility. The corresponding planning horizon averages are used for investment and flexibility terms, while time dependent weights are retained for operation and loading. The peak loading term \(C^\mathrm{peak}\) remains independently penalized as a worst case security measure. DER expansion is excluded in Stage I to enable topology screening without resource investment interference.

Candidate tie lines are further evaluated using the flexibility index $\Pi_e$. The three terms in \eqref{eq31} quantify reconfiguration loop value, inter feeder support, and restoration capability, respectively. The restoration contribution is evaluated by $\Pi^\mathrm{nk}_e$. \(\Gamma(\cdot)\) denotes the load weighted fraction of buses connected to a root bus.
\begin{equation}
\label{eq31}
\Pi_e=
\nu_\mathrm{cyc}\Pi^\mathrm{cyc}_e+
\nu_\mathrm{inter}\Pi^\mathrm{inter}_e+
\nu_{nk}\Pi^\mathrm{nk}_e.
\end{equation}
\begin{equation}
\label{eq32}
\Pi^\mathrm{nk}_e=
\frac{100}{N_\mathrm{out}}
\sum_{r=1}^{N_\mathrm{out}}
[
\Gamma(\mathcal{E}^{0}\setminus\mathcal{O}_r\cup\{e\})
-\Gamma(\mathcal{E}^{0}\setminus\mathcal{O}_r)
],
\end{equation}

For each candidate tie line \(e\in\mathcal{E}^{c}\),
\(y^{I}_e\in\{0,1\}\) denotes the Stage-I binary construction variable,
with \(y^{I}_e=1\) indicating the inclusion of candidate \(e\) in the
Stage-I solution. The Stage-I construction decision is integrated with
the flexibility index \(\Pi_e\) to establish a unified ranking criterion. The resulting candidate set is defined as expression \eqref{eq33}.
\begin{equation}
\label{eq33}
\mathcal{E}^{scr}=
\operatorname{TopK}_{e\in\mathcal{E}^{c}}
\{
M_{scr}\mathbb{I}(y^{I}_e>0.5)+\Pi_e
\}.
\end{equation}
where \(\mathbb{I}(\cdot)\) denotes the indicator function and
\(M_{scr}\) is a screening coefficient used to distinguish candidate  tie lines
identified by the Stage-I optimization. The operator
\(\operatorname{TopK}(\cdot)\) retains the $K$ highest ranked candidate tie lines. Accordingly,
\(\mathcal{E}^{scr}\) constitutes the reduced candidate  tie line set
for Stage II. The final topology is not prescribed by Stage I, as
all retained topology decisions are jointly re-optimized with
multi-energy resource expansion in Stage II.

\subsubsection{Stage II: Coordinated Topology-Resource Expansion}

Stage II determines the final topology-resource expansion plan based on the screened tie line candidate set \(\mathcal{E}^{scr}\), the selected planning critical scenarios, the uncertainty adjusted operating conditions, and the dynamic objective weights obtained from the preceding stages. Unlike Stage I, which is restricted to topology candidate screening, Stage II jointly optimizes network reinforcement, sectionalizing switch installation, and the siting and sizing of local multi-energy resources. The resulting investment decisions are evaluated under scenario dependent network operation, AI control residual risks, and self-reliance requirements.

AI control residual risks is incorporated through uncertainty dependent operating headroom. The voltage security region is defined by \eqref{eq39} and \eqref{eq40}.
\begin{align}
(\underline V+\delta^{V}_{t})^2
&\le
v_{i,t}
\le
(\overline V-\delta^{V}_{t})^2,
\quad \forall i,t,
\label{eq39}
\\
\delta^{V}_{t}
=
\min\{
&\bar\delta^{V},
\delta^{V}_{0}
+\delta^{V}_{A}\sigma^\mathrm{AI}_{t}
\}.
\label{eq40}
\end{align}

Similarly, the available branch capacity is adjusted according to the AI control residual risks via \eqref{eq41}-\eqref{eq43}.
\begin{align}
\bar S_{e,t}
&=
(1-\rho^\mathrm{line}_{t})\bar S_e,
\label{eq41}
\\
\rho^\mathrm{line}_{t}
&=
\min\{
\bar\rho^\mathrm{line},
\rho^\mathrm{line}_{0}
+\rho^\mathrm{line}_{A}\sigma^\mathrm{AI}_{t}
\},
\label{eq42}
\\
P_{e,t}^{2}&+Q_{e,t}^{2}
\le
\bar S_{e,t}^{2}z_{e,t}.
\label{eq43}
\end{align}

According to \eqref{eq39}--\eqref{eq43}, increasing AI-control uncertainty narrows the admissible voltage range and reserves additional branch capacity headroom. The uncertainty adjusted conditions developed in Section~\ref{subsec2.1} are therefore translated directly into security requirements for expansion decisions.

In addition to operational security, Stage II imposes self-reliance requirements at both system and local area levels. System wide dependence on the upstream grid is constrained by \eqref{eq:upstream_dependency}. \(\rho^\mathrm{up}\) denotes the target upstream dependency ratio and \(\zeta^\mathrm{up}\) is a penalized feasibility slack.
\begin{equation}
\label{eq:upstream_dependency}
\sum_{r\in\mathcal{R}}
\sum_{t\in\mathcal{T}}
P^\mathrm{imp}_{r,t}
\le
\rho^\mathrm{up}
\sum_{i\in\mathcal{N}}
\sum_{t\in\mathcal{T}}
\widehat p^\mathrm{L}_{i,t}
+\zeta^\mathrm{up},
\end{equation}

For each feeder area \(\mathcal{A}_a\), the effective local demand and supply are defined as \eqref{eq166} and \eqref{eq177}. Local supply adequacy is then enforced through expression \eqref{eq:local_balance}.

\begin{equation}
\label{eq166}
D^\mathrm{area}_{a,t}
=
\sum_{i\in\mathcal{A}_a}
p^\mathrm{L,eff}_{i,t},
\end{equation}
\begin{equation}
\label{eq177}
S^\mathrm{area}_{a,t}
=
\sum_{i\in\mathcal{A}_a}
p^\mathrm{G,eff}_{i,t}.
\end{equation}
\begin{equation}
\label{eq:local_balance}
S^\mathrm{area}_{a,t}
+\zeta^\mathrm{bal}_{a,t}
\ge
\rho^\mathrm{bal}
D^\mathrm{area}_{a,t},
\qquad
\forall a,t.
\end{equation}
The system level and local area requirements jointly limit sustained reliance on upstream supply while preserving feasible operation under geographically heterogeneous demand and resource availability.

The final Stage-II objective explicitly incorporates the five dynamic
planning weights obtained in Section~\ref{subsec2.2}.
\begin{align}
\min \mathcal{J}^{II}
=&\;
\bar{\omega}^\mathrm{tie}C^\mathrm{tie}
+
\bar{\omega}^\mathrm{base}C^\mathrm{base}
+
C^\mathrm{DER}
+
C^\mathrm{ope}_{\omega}
+
C^\mathrm{load}_{\omega}
+
C^\mathrm{peak}
+
\frac{1}{|\mathcal{T}|}\left(C^\mathrm{up}+C^\mathrm{bal}\right)
-
R^\mathrm{host}
-
\bar{\omega}^\mathrm{flex}R^\mathrm{flex}.
\label{eq59}
\end{align}

Here, \(\bar{\omega}^\mathrm{tie}\),
\(\bar{\omega}^\mathrm{base}\), and
\(\bar{\omega}^\mathrm{flex}\) denote the planning horizon averages of the corresponding objective weights. Thus, the five dimensional weight vector acts exclusively on tie line investment, sectionalizing switch investment, operation, loading stress, and topology flexibility, whereas the remaining objective terms retain their prescribed
economic or planning coefficients. The time-summed penalty terms are normalized by the number of operating points $|\mathcal{T}|$, so that all operational terms are expressed per operating point and the weight magnitudes determine the relative emphasis among the five weighted objectives. Detailed formulations are provided in Appendix~\ref{app:operation}.

The output of Stage II is the final topology-resource expansion portfolio, including the selected tie line investments, sectionalizing switch installations, and the locations and capacities of local multi-energy resources. Stage I therefore reduces the topology candidate space, whereas Stage II jointly resolves the network and resource investments required to satisfy the retained high-risk operating conditions, AI control residual risks aware security margins, and self-reliance requirements.

\section{Case Study}
\label{section3}

\subsection{Test System and Data Preparation}
\label{subsec3.1}

The proposed framework is validated on a modified double IEEE 33-bus system, forming a 66-bus medium voltage network with upstream connections at Bus~1 and Bus~34. Standard IEEE 33-bus branch data are adopted with a nominal voltage of 12.66~kV, a base power of 10~MVA, and an existing normally open tie line between Bus~18 and Bus~51. The second subsystem load is increased to induce asymmetric planning stress. Annual bus level profiles for load, PV, EV charging, heat pumps, bioenergy, BESS siting, and hydrogen conversion are generated from public datasets~\cite{meinecke2020simbench, elaadnl2025laadprofielengenerator,copernicus2026cams,opsd2023when2heat,ned2026biomasspower}. Four load datasets and six reduced temporal representations are considered for the sensitivity analysis.

The AI controller reliabilities $r^{k}$ are set to 0.970, 0.975, 0.965, 0.960, and 0.980 for EV, BESS, PV, hydrogen, and communication, respectively, with $\kappa^{k}$ between 0.07 and 0.09, $\lambda^{k}$ between 0.035 and 0.055, $\eta_d=0.5$, and $\sigma^{\mathrm{AI}}_{s,t}$ bounded to $[0, 0.45]$. These weights reflect a priority ordering rather than a calibration. In $\boldsymbol{\alpha}$, the supply instability receives the largest weight as the most direct indicator of infrastructure inadequacy, followed by the planning regret. The uncertainty terms receive smaller weights because they already affect the instability probability through the uncertainty-dependent derating in \eqref{eq7}--\eqref{eq8}, and larger weights would count them twice. In $\boldsymbol{\beta}$, the worst-period danger dominates because the expansion plan must remain feasible under the most critical operating periods, while the mean instability, regret, and uncertainty terms distinguish scenarios with similar worst-period danger. The AI control residual risk components use tail-error priors of 0.03, 0.025, 0.035, 0.04, and 0.02 for EV, BESS, PV, hydrogen, and communication delay, respectively, with $\eta_d=0.5$ and $\sigma^{\mathrm{AI}}_{s,t}$ bounded to $[0, 0.45]$. For all MISOCP cases, Stage~I screens 20 candidate tie lines and passes the Top-12 to Stage~II, where exactly three new tie lines, with at most one per bus, up to ten sectionalizing switches, and multiple DER expansions are co-optimized. The upstream dependency target and the local balancing constraint with $\rho^{bal}=0.10$ are imposed via penalized slacks. Uncertainty margins with $z_{\alpha}=1.28$ are applied to demand, generation, storage, hydrogen conversion, and AI control residual risks. PV/BESS inverter reactive support is considered, and diagnostic slacks are retained for PV/BESS only cases. All models are implemented in Pyomo and solved with Gurobi~12.0 using a relative MIP gap of 5\%, with time limits of 1~h for Stage~I and 6~h for Stage~II.

\subsection{Scenario Screening and Dynamic Weight Sensitivity}
\label{subsec3.2}

\begin{figure}
\centering
\includegraphics[width=0.85\linewidth]{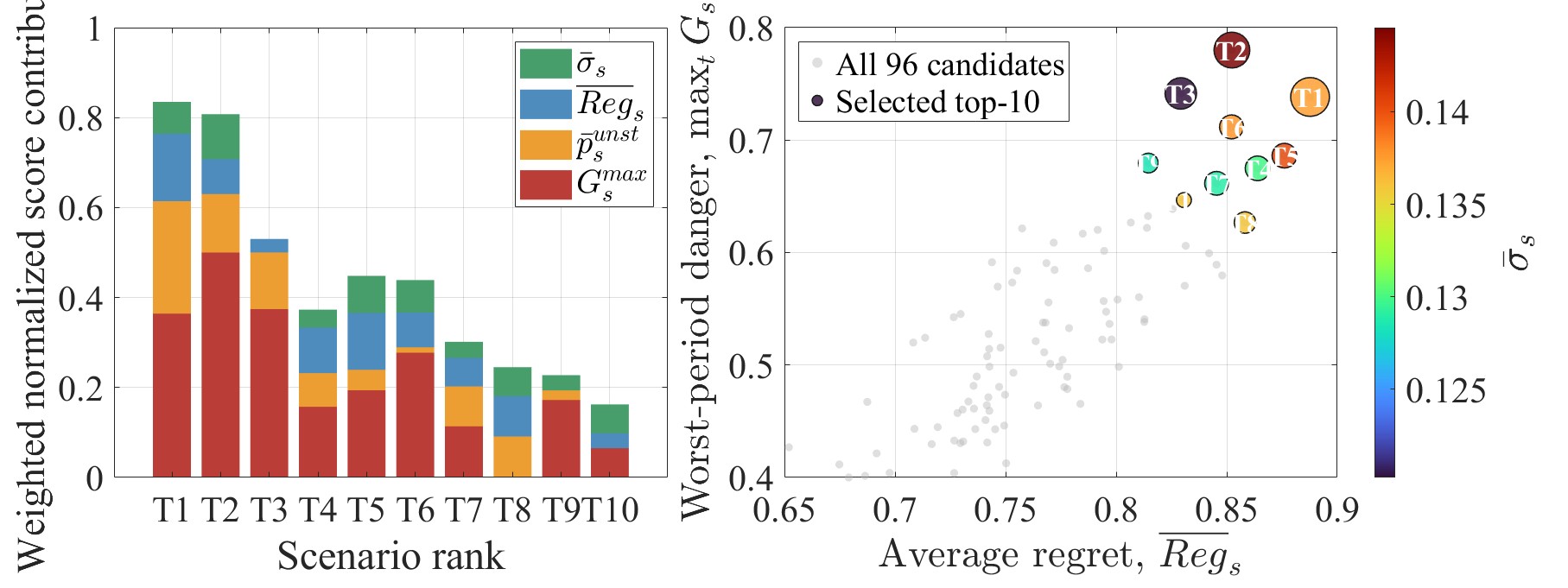}
\caption{Goal oriented annual scenario screening:
(a) contributions of danger, instability, regret, and uncertainty to the Top-10 selection scores; and
(b) all 96 candidate scenarios in the regret--worst period danger space, where labeled colored markers denote the selected Top-10 and color indicates mean uncertainty.
The selected scenarios represent joint high-risk operating conditions.}
\label{fig:case_top10_scenarios}
\vspace{-0.2cm}
\end{figure}
\begin{figure}
\centering
\includegraphics[width=0.95\linewidth]{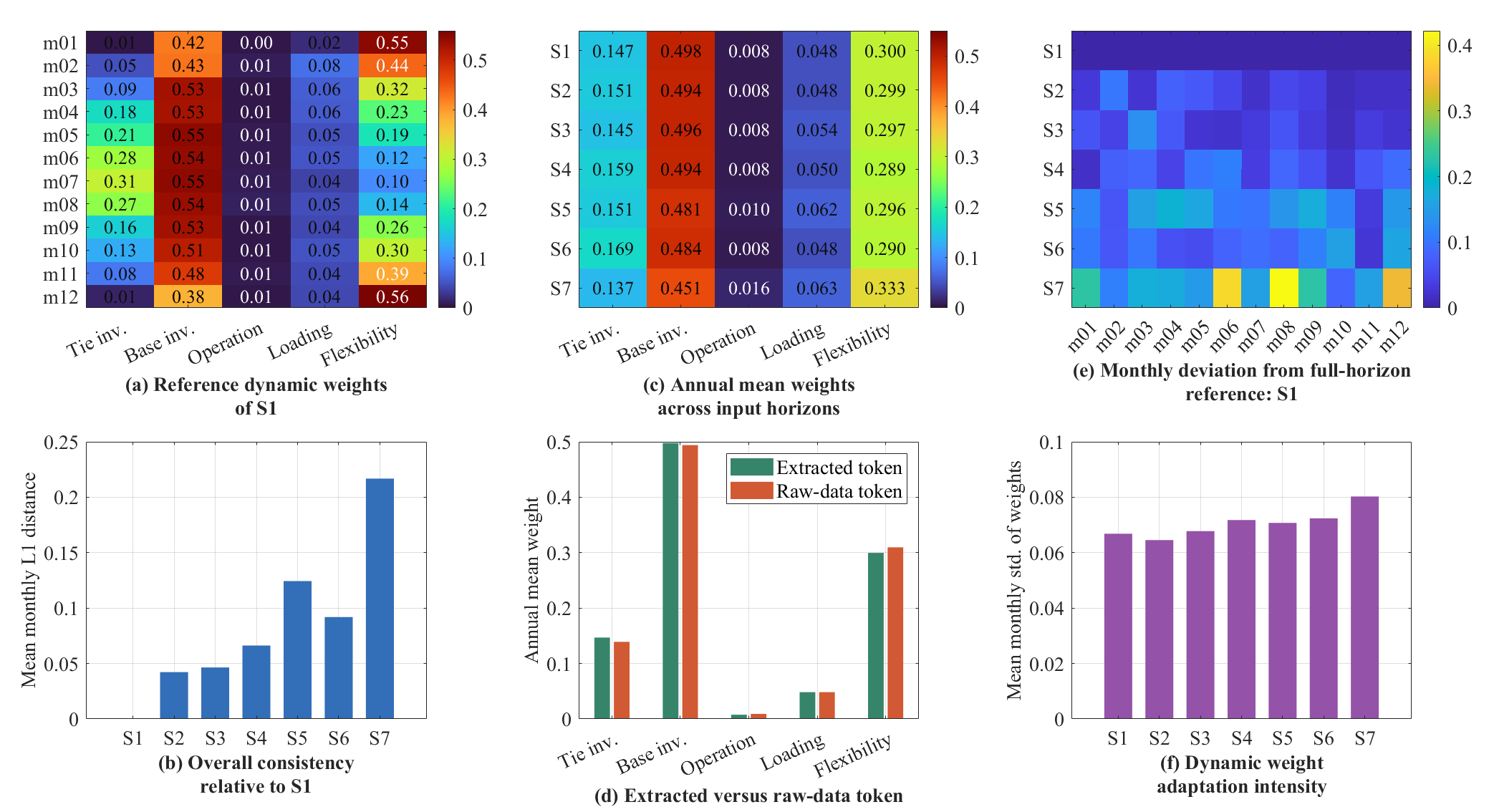}
\caption{Sensitivity of learned planning preferences to temporal representation:
(a) monthly objective weights for S1;
(b) mean monthly $\ell_1$ distance from S1;
(c) annual mean objective weights across input horizons;
(d) comparison of extracted and raw daily tokens;
(e) monthly deviation from S1; and
(f) temporal adaptation intensity.
The results identify temporal representations that preserve full horizon planning preferences.}
\label{fig:weight_learning_sensitivity}
\vspace{-0.3cm}
\end{figure}

The analytical risk evaluator in Fig.~\ref{fig1} screens 96 candidate scenarios and exports the Top-10 high-risk scenarios. The ranking uses the scenario level score in \eqref{eq25}, which combines worst period danger, instability probability, regret, and AI control residual risks. Thus, the selected scenarios capture not only high load cases, but also states with high operational stress, control risk exposure, and unfavorable planning trade offs. Fig.~\ref{fig:case_top10_scenarios} shows the Top-10 scenarios. Their concentration in the upper right region confirms that the evaluator prioritizes scenarios with both high regret and high danger, and the right-hand plot further indicates that the selected scenarios are associated with high risk levels. Among these, Top-1--Top-3 are jointly used for MISOCP planning, whereas Top-4--Top-10 are reserved for out-of-sample validation after fixing the investment and topology decisions. Each scenario is represented by its highest-risk day in every month at hourly resolution, giving 288 operating points per scenario and 864 for the joint planning horizon.

The sensitivity of the learned objective weights is further examined under different historical load representations and temporal sampling resolutions. Four annual load datasets are used to test whether the learned planning preference is sensitive to the historical load source and scaling, while six temporal sampling settings are used to examine whether the Transformer based weight generator remains stable under input dimension reduction. Fig.~\ref{fig:weight_learning_sensitivity} presents the corresponding weight learning sensitivity results. As shown in Fig.~\ref{fig:weight_learning_sensitivity}(a), under the full horizon reference S1, the learned objective weights vary across months rather than remaining constant, which motivates the use of monthly weights. Figs.~\ref{fig:weight_learning_sensitivity}(b) and (e) quantify the deviation of the reduced temporal representations S2--S7 from S1: the learned weights remain close to S1 when at least two complete days per month are sampled, whereas a single day per month leads to a noticeable deviation, with a mean monthly $\ell_1$ distance of about 0.22. Fig.~\ref{fig:weight_learning_sensitivity}(c) confirms that the annual mean weights are preserved across these horizons, and Fig.~\ref{fig:weight_learning_sensitivity}(f) shows that the month-to-month adaptation of the weights is retained. Finally, Fig.~\ref{fig:weight_learning_sensitivity}(d) compares the physics-informed daily tokens with raw daily profiles and shows that the tokenized representation reduces the input dimensionality without materially altering the learned planning preference. The learned weights remain stable when at least two complete days per month are sampled, whereas a single day per month leads to a noticeable deviation from the full horizon reference. Overall, the results support the use of monthly weights and show that the proposed tokenized representation reduces input dimensionality without materially altering the learned planning preference. S1--S7 denote temporal representation cases used for weight learning sensitivity analysis, whereas T1--T10 denote the Top-10 operationally dangerous scenarios selected for downstream planning.

\subsection{MISOCP Case Setup}
\label{subsec3.3}

The case study reports metrics from three perspectives: self-reliance, operational security, and topology flexibility, where the latter is measured by the flexibility index $\Pi_e$ of the built tie lines in \eqref{eq31}, covering loop value, inter-feeder support, and $N$-$k$ restoration capability.
\begin{align}
\rho^\mathrm{up} &= 100\frac{\sum_{t}P^\mathrm{grid}_{t}}{\sum_{t}D_{t}+\varepsilon}, \\
\rho^\mathrm{loc} &= 100\frac{\sum_{t}S^\mathrm{loc}_{t}}{\sum_{t}D_{t}+\varepsilon}.
\end{align}

\begin{table}[t]
\centering
\caption{Cases with different topology, DER, uncertainty reserve, objective weighting, and dispatchable resource settings}
\label{table1}
\small
\setlength{\tabcolsep}{3.5pt}
\renewcommand{\arraystretch}{1.12}

\begin{tabular*}{\linewidth}{@{\extracolsep{\fill}}llccccc@{}}
\toprule
\multirow{2}{*}{\textbf{Case}} &
\multirow{2}{*}{\textbf{Focus}} &
\multicolumn{5}{c}{\textbf{Model configuration}} \\
\cmidrule(lr){3-7}
& &
\textbf{Weights} &
\textbf{Topology} &
\textbf{DER resources} &
\textbf{AI reserve} &
\textbf{$N_t$} \\
\midrule
G1-C1 & Topology only        & AI-dyn. & Yes & No        & No  & 864 \\
G1-C2 & DER co-planning      & AI-dyn. & Yes & PV/BESS   & No  & 864 \\
G1-C3 & Full model           & AI-dyn. & Yes & PV/BESS   & Yes & 864 \\
G1-C4 & Horizon sensitivity  & AI-dyn. & Yes & PV/BESS   & Yes & 288 \\
\midrule
G2-C1 & Equal weights        & Equal   & Yes & PV/BESS   & Yes & 288 \\
G2-C2 & Learned weights      & AI-dyn. & Yes & PV/BESS   & Yes & 288 \\
G2-C3 & Peak-scaled load     & AI-dyn. & Yes & PV/BESS   & Yes & 864 \\
G2-C4 & IEEE33-random load   & AI-dyn. & Yes & PV/BESS   & Yes & 864 \\
\midrule
G3-C1 & BIO only             & AI-dyn. & Yes & PV/BESS+BIO    & Yes & 864 \\
G3-C2 & BIO+H$_2$            & AI-dyn. & Yes & PV/BESS+BIO/H$_2$ & Yes & 864 \\
G3-C3 & Temporal sensitivity & AI-dyn. & Yes & PV/BESS+BIO/H$_2$ & Yes & 288/1728 \\
G3-C4 & OOS operation        & Fixed plan & Fixed & Fixed BIO/H$_2$ & No & 288 \\
\bottomrule
\end{tabular*}
\end{table}

Here, $P^\mathrm{grid}_{t}$ denotes the upstream grid import, $D_t$ is the total effective demand, $S^\mathrm{loc}_{t}$ is the available local supply, and $\varepsilon$ is a small positive constant. Operational performance and security are assessed using average and peak branch loading, overloaded line count, minimum voltage, voltage violation duration, load shedding, and renewable spillage. Network flexibility and restoration capability are further characterized by the flexibility index $\Pi_e$ and its sampled $N$-$k$ restoration term $\Pi^\mathrm{nk}_e$ in \eqref{eq31}--\eqref{eq32}, which enter the DORI component $I^\mathrm{flex}$.

For out-of-sample validation, the fixed topology and investments are evaluated on $\mathcal{S}^\mathrm{val}$, with $V^\mathrm{env,min}_{i}$, $V^\mathrm{env,avg}_{i}$, and $V^\mathrm{env,max}_{i}$ reported as the voltage envelope over all retained scenarios.
The validation metrics are computed as:

\begin{equation} \begin{aligned} \bar{\rho}^\mathrm{grid} &= \frac{1}{|\mathcal{S}^\mathrm{val}|} \sum_{s\in\mathcal{S}^\mathrm{val}} 100 \frac{\sum_{t\in\mathcal{T}^\mathrm{val}_{s}}P^\mathrm{grid}_{s,t}} {\sum_{t\in\mathcal{T}^\mathrm{val}_{s}}D_{s,t}+\varepsilon},\\ \bar{\rho}^\mathrm{loc} &= \frac{1}{|\mathcal{S}^\mathrm{val}|} \sum_{s\in\mathcal{S}^\mathrm{val}} 100 \frac{\sum_{t\in\mathcal{T}^\mathrm{val}_{s}}S^\mathrm{loc}_{s,t}} {\sum_{t\in\mathcal{T}^\mathrm{val}_{s}}D_{s,t}+\varepsilon},
\end{aligned} \end{equation}

The worst case peak line loading $L^\mathrm{peak}$ and minimum voltage $V^{\min}$ are reported over all validation scenarios, branches, buses, and time intervals, together with the numbers of hours with undervoltage, $H^\mathrm{V}$, and line overload, $H^\mathrm{O}$.

The cap avoids over interpreting periods in which local generation temporarily exceeds local served demand.
For post optimization self-organization assessment, Distributed operation index (DORI) is defined as \eqref{eq277}.
\begin{equation}
\label{eq277}
\mathrm{DORI}=100\sum_{k\in\mathcal{K}^{D}}\gamma_k I_k.
\end{equation}
where $\mathcal{K}^{D}=\{\mathrm{self,loc,volt,load,flex,val}\}$, and $I_k$ denotes the corresponding normalized value. The fixed nonnegative weights $\gamma_k$ sum to one. In this study, $\gamma_k$ is set to 0.25, 0.20, 0.15, 0.15, 0.15, and 0.10 for $k=$ self, loc, volt, load, flex, and val, respectively, where $I^\mathrm{self}=1-\rho^\mathrm{up}/100$, $I^\mathrm{loc}=\min\{\rho^\mathrm{loc}/100,1\}$, $I^\mathrm{volt}=\min\{\max\{(V^{\min}-0.90)/0.05,0\},1\}$, and $I^\mathrm{load}=1-L^\mathrm{peak}/100$. DORI is reported only for comparison and is not imposed as an optimization constraint.

\subsection{Topology--DER Co-Planning and Uncertainty Reserves}
\label{subsubsec3.4}

This group evaluates the contribution of the operation-constrained MISOCP planning architecture. As shown in Table~\ref{table2}, the original network (G1-C0) depends on the upstream grid for 88.1\% of the effective demand, and 38 buses fall below 0.95~p.u. under the selected high-risk operating days, with a minimum voltage of 0.894~p.u. The topology only case (G1-C1) builds three new tie lines, which strengthen inter-feeder support and $N$-$k$ restoration capability in the flexibility index. Under strict radial operation, however, closing a tie line requires opening a sectionalizing switch, and no switch is installed in this case. The new tie lines therefore remain normally open as backup paths, and both upstream dependency and voltage security remain essentially unchanged. When PV and BESS are co-optimized with topology (G1-C2), the upstream dependency decreases to 70.7\%, the local supply ratio increases from 12.3\% to 32.9\%, the minimum voltage improves to 0.910~p.u., and the aggregated voltage violation decreases by 92\% relative to G1-C1. Although the increase in minimum voltage appears modest, it reduces the deepest violation below the 0.95~p.u. limit from 0.056 to 0.040~p.u., i.e., by about 29\%. At the 12.66~kV level, this corresponds to approximately 200~V, which is comparable to two to three tap steps of a conventional step voltage regulator and would otherwise require dedicated voltage-control investment. The PV capacity reaches its siting bound of 5.34~MW, indicating that local generation is limited by the admissible PV sites rather than by the planning objective.

The full model with AI control residual risk reserves (G1-C3) selects nearly the same resources, with a slightly smaller BESS capacity, while being evaluated under stricter voltage headroom and line-loading reserves. Relative to G1-C0 under the same reserve settings, the voltage violation decreases by 91\%, and the upstream dependency and local supply ratio remain close to those of G1-C2. Thus, embedding the reserves does not lead to additional investment conservatism in this test system. However, 32 buses still fall below 0.95~p.u. at some operating point, which shows that PV/BESS-based expansion alone cannot fully remove undervoltage under the high-risk operating days. With the reduced horizon (G1-C4, one highest-risk day per season), the resource capacities remain similar, but the planner selects a different tie set and installs one sectionalizing switch to activate reconfiguration. Hence, the temporal representation mainly affects switching decisions rather than resource sizing.

\begin{table}[t]
\centering
\caption{Planning results for topology, DER expansion, and uncertainty aware reserve modeling}
\label{table2}
\small
\setlength{\tabcolsep}{3.0pt}
\renewcommand{\arraystretch}{1.12}

\resizebox{\linewidth}{!}{%
\begin{tabular}{@{}lrrrrrrrrrc@{}}
\toprule
\multirow{2}{*}{\textbf{Case}} &
\multicolumn{2}{c}{\textbf{Energy dependence}} &
\multicolumn{3}{c}{\textbf{Line loading}} &
\multicolumn{3}{c}{\textbf{Voltage security}} &
\multicolumn{2}{c}{\textbf{Expansion}} \\
\cmidrule(lr){2-3}
\cmidrule(lr){4-6}
\cmidrule(lr){7-9}
\cmidrule(lr){10-11}
&
$\boldsymbol{\rho^{\mathrm{up}}}$ (\%) &
$\boldsymbol{\rho^{\mathrm{loc}}}$ (\%) &
$\boldsymbol{L^{\mathrm{avg}}}$ (\%) &
$\boldsymbol{L^{\mathrm{peak}}}$ (\%) &
$\boldsymbol{N^{\mathrm{over}}}$ &
$\boldsymbol{V^{\min}}$ (p.u.) &
$\boldsymbol{N^{V<0.95}}$ &
$\boldsymbol{\Sigma V^{\mathrm{viol}}}$ &
$\boldsymbol{P^{\mathrm{DER}}}$ (MW) &
\textbf{Tie/sw.} \\
\midrule
G1-C0 & 88.1 & 12.3 & 3.23 & 38.3 & 0 & 0.894 & 38 & 164.8 & 0.00 & 0/0 \\
G1-C1 & 87.8 & 12.3 & 3.23 & 38.3 & 0 & 0.894 & 38 & 104.3$^{\dagger}$ & 0.00 & 3/0 \\
G1-C2 & 70.7 & 32.9 & 2.72 & 37.3 & 0 & 0.910 & 30 & 7.9$^{\dagger}$ & 7.32 & 3/0 \\
G1-C3 & 71.0 & 32.8 & 2.72 & 37.3 & 0 & 0.910 & 32 & 15.5 & 7.16 & 3/0 \\
G1-C4 & 71.5 & 31.7 & 2.77 & 35.2 & 0 & 0.910 & 38 & 10.6 & 7.26 & 3/1 \\
\bottomrule
\end{tabular}%
}

\vspace{0.5mm}
\parbox{\linewidth}{\footnotesize $\Sigma V^{\mathrm{viol}}$: aggregated undervoltage slack (p.u.$^2$) under the case-specific security margins; $^{\dagger}$evaluated without AI reserves. $P^{\mathrm{DER}}$: installed PV and BESS capacity. G1-C4 is evaluated on its own reduced horizon.}
\end{table}

\subsection{Effect of Learned Objective Weights}
\label{subsubsec3.4b}

\begin{figure}[pos=htbp]
\centering

\includegraphics[width=0.85\linewidth]{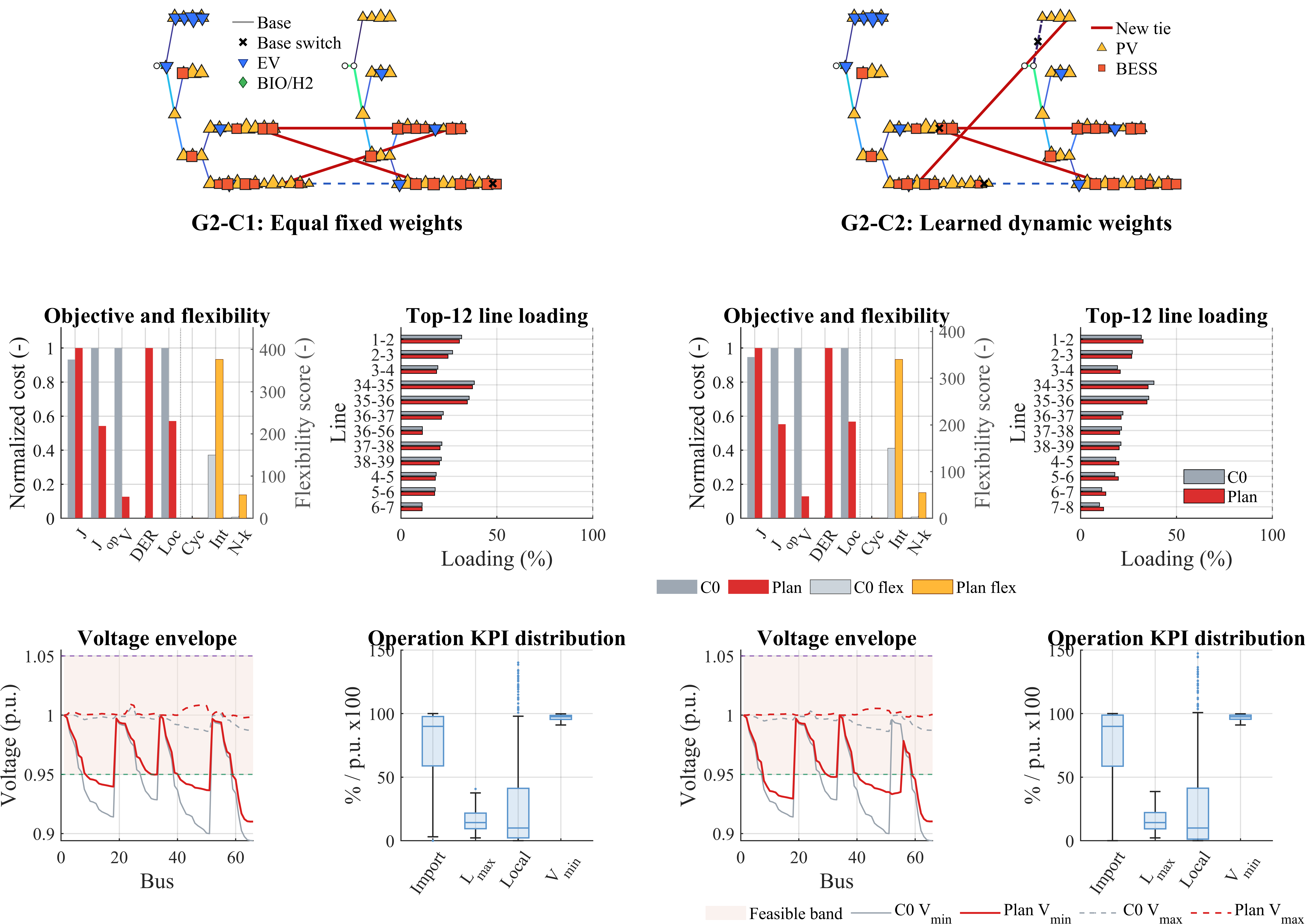}

\vspace{0.1cm}

\includegraphics[width=0.85\linewidth]{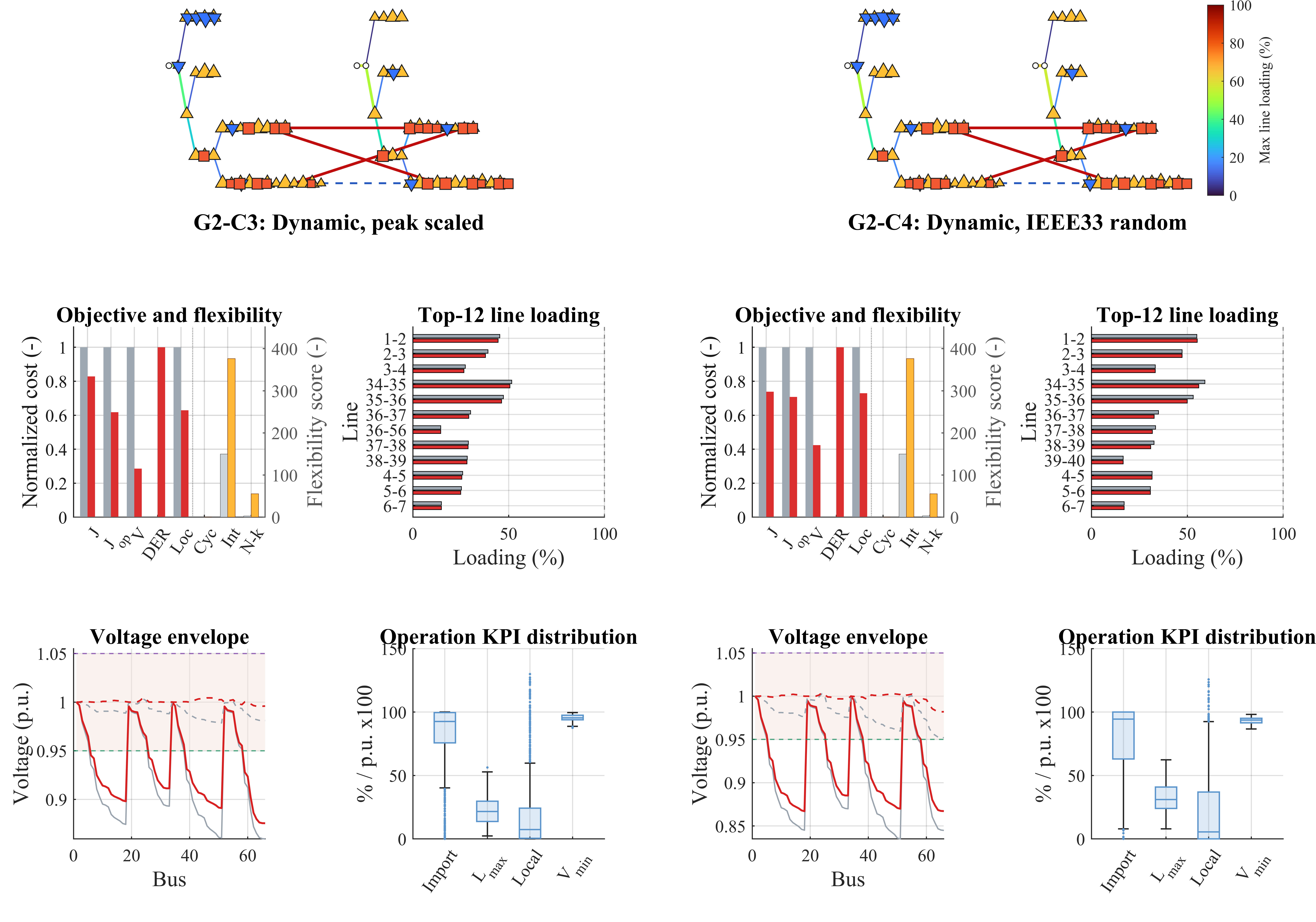}

\vspace{-0.15cm}

\caption{Impact of objective weighting on planning outcomes. For each case, the upper panel shows the topology and DER allocation, where red lines mark the new tie lines (normally open unless reconfiguration is activated) and the line colour indicates the loading from yellow to dark red; the middle panels compare the objective, flexibility, and critical line loading of the plan (red/yellow) with C0 (grey); and the lower panels show the voltage envelope and operational KPI distributions. G2-C1 and G2-C2 use equal fixed and learned monthly weights, respectively, on the reduced horizon (one highest-risk day per season, 288 operating points); G2-C3 and G2-C4 apply learned weights to peak-scaled and IEEE33-random profiles over the full horizon.}
\label{fig6}
\vspace{-0.2cm}
\end{figure}

Fig.~\ref{fig6} compares equal fixed weights (G2-C1) with the learned monthly weights (G2-C2) on the reduced horizon, and applies the learned weights to peak-scaled (G2-C3) and IEEE33-random (G2-C4) load profiles. The learned weights change how network flexibility is used. With equal weights, the planner installs a single sectionalizing switch and keeps the existing tie line closed in 97\% of the operating points, whereas the learned weights select a different tie set, install three sectionalizing switches, and close two of the new tie lines in 7--15\% of the operating points. Correspondingly, the flexibility score increases from 19.5 to 27.8. This shift does not improve voltage security in the present test system: the PV and BESS capacities are identical, the upstream dependency remains about 71\%, the aggregated voltage violation is comparable (10.4 versus 10.2), and the number of buses below 0.95~p.u. increases from 31 to 38. Renewable spillage also increases from 17.5 to 36.1~MWh. Over the full planning horizon, both weightings yield identical investment and topology decisions, and the differences are limited to operation, mainly renewable spillage. Therefore, the learned weights mainly shift the planning emphasis towards flexibility and reconfiguration, rather than improving the security indicators in this system.

Under the peak-scaled and IEEE33-random profiles, the planning problem becomes considerably more stressed. Relative to their own baselines, the upstream dependency decreases from 92.2\% to 79.8\% and from 90.8\% to 77.6\%, and the aggregated voltage violation is reduced by 71\% and 58\%, respectively. Nevertheless, 42 buses remain below 0.95~p.u. in both cases, with minimum voltages of 0.875 and 0.867~p.u. These results confirm that, under stressed load profiles, the achievable security improvement is limited mainly by the local resource potential rather than by the objective weighting.


\subsection{Dispatchable Local Resources and Out-of-Sample Validation}
\label{subsubsec3.5}

This group evaluates whether dispatchable local resources improve self-reliance beyond PV/BESS-based expansion. As shown in Tables~\ref{table3} and~\ref{tab:resource_comparison}, the PV/BESS-based plan (G1-C3) retains 71.0\% upstream dependency and a DORI of 49.3\%, mainly limited by self-sufficiency, local supply, and voltage security. Adding bioenergy (G3-C1) reduces the upstream dependency to 1.86\% and raises DORI to 96.9\%, while all buses remain above 0.95~p.u. With hydrogen-to-power (G3-C2), the network becomes fully self-sufficient over the planning horizon, and DORI increases further to 97.4\%. Notably, hydrogen-to-power replaces new PV in G3-C2, indicating that firm conversion capacity is more valuable than additional PV during the high-risk winter periods in which the residual imports of G3-C1 occur. Since new bioenergy and hydrogen-to-power units provide firm output at their capacity factors, surplus generation during low-demand periods is spilled, resulting in high spillage in both cases. In all cases, the new tie lines remain normally open under the full horizon, so the self-reliance gains are delivered by local resources while preserving the original radial configuration.

\begin{table}[t]
\centering
\caption{DORI and component level contributions}
\label{table3}
\small
\setlength{\tabcolsep}{3.0pt}
\renewcommand{\arraystretch}{1.12}

\begin{tabular*}{\linewidth}{@{\extracolsep{\fill}}lrrrrrrr@{}}
\toprule
\multirow{2}{*}{\textbf{Case}} &
\multirow{2}{*}{\textbf{DORI (\%)}} &
\multicolumn{6}{c}{\textbf{Component level contributions (\%)}} \\
\cmidrule(lr){3-8}
&
&
$\boldsymbol{I^\mathrm{self}}$ &
$\boldsymbol{I^\mathrm{loc}}$ &
$\boldsymbol{I^\mathrm{volt}}$ &
$\boldsymbol{I^\mathrm{load}}$ &
$\boldsymbol{I^\mathrm{flex}}$ &
$\boldsymbol{I^\mathrm{val}}$ \\
\midrule
G1-C3 & 49.25 & 29.03 & 32.80 & 20.54 & 62.67 & 93.28 & 89.58 \\
G3-C1 & 96.92 & 98.14 & 100.00 & 100.00 & 89.31 & 93.28 & 100.00 \\
G3-C2 & 97.38 & 100.00 & 100.00 & 100.00 & 89.30 & 93.24 & 100.00 \\
\bottomrule
\end{tabular*}
\end{table}

\begin{table}[t]
\centering
\caption{Comparison of installed resources and self-reliance performance}
\label{tab:resource_comparison}
\footnotesize
\setlength{\tabcolsep}{3.0pt}
\renewcommand{\arraystretch}{1.12}

\begin{tabular*}{\linewidth}{@{\extracolsep{\fill}}lrrrrrrrrr@{}}
\toprule
\multirow{2}{*}{\textbf{Case}} &
\multicolumn{5}{c}{\textbf{Installed capacity (MW)}} &
\multicolumn{4}{c}{\textbf{Performance indicators}} \\
\cmidrule(lr){2-6}
\cmidrule(lr){7-10}
&
$\boldsymbol{P^{\mathrm{PV}}}$ &
$\boldsymbol{P^{\mathrm{BIO}}}$ &
$\boldsymbol{P^{\mathrm{H2}}}$ &
$\boldsymbol{P^{\mathrm{B}}}$ &
$\boldsymbol{P^{\mathrm{disp}}}$ &
$\boldsymbol{\rho^{\mathrm{up}}}$ (\%) &
$\boldsymbol{\rho^{\mathrm{self}}}$ (\%) &
$\boldsymbol{\rho^{\mathrm{loc}}}$ (\%) &
$\boldsymbol{E^{\mathrm{spill}}}$ (MWh) \\
\midrule
G1-C3 & 5.34 & 0.00 & 0.00 & 1.82 & 1.82  & 71.00 & 29.00  & 32.80  & 125.6 \\
G3-C1 & 2.67 & 7.11 & 0.00 & 1.71 & 8.82  & 1.86  & 98.14  & 157.24 & 2185.6 \\
G3-C2 & 0.00 & 5.64 & 2.61 & 1.86 & 10.11 & 0.00  & 100.00 & 166.95 & 1896.8 \\
\bottomrule
\end{tabular*}

\vspace{0.5mm}
\parbox{\linewidth}{\footnotesize $P^{\mathrm{disp}}=P^{\mathrm{BIO}}+P^{\mathrm{H2}}+P^{\mathrm{B}}$; $\rho^{\mathrm{self}}=100-\rho^{\mathrm{up}}$; $E^{\mathrm{spill}}$ is accumulated over the 864 hourly operating points.}
\end{table}

Table~\ref{table4} examines the sensitivity of the G3 decisions to the temporal representation. Under the full horizon and the extended horizon with two highest-risk days per month, the same three tie lines are selected without sectionalizing switches, and the installed capacities differ by less than 0.25~MW. With only one highest-risk day per season, G3-C1 selects a different tie set and installs two sectionalizing switches, consistent with the observation in G1-C4 that a coarse temporal representation mainly alters switching decisions. The self-reliance performance is nevertheless robust: the upstream dependency remains below 2\% for G3-C1 and zero for G3-C2 across all horizons, peak line loading stays at about 10.7\%, and DORI varies by at most about 3 percentage points.

\begin{table}[t]
\centering
\caption{Temporal-resolution sensitivity of topology decisions}
\label{table4}
\small
\setlength{\tabcolsep}{3.0pt}
\renewcommand{\arraystretch}{1.15}

\begin{tabular*}{\linewidth}{@{\extracolsep{\fill}}lllcrrrr@{}}
\toprule
\multirow{2}{*}{\textbf{Case}} &
\multirow{2}{*}{\textbf{Days / $N_t$}} &
\multirow{2}{*}{\textbf{Built ties}} &
\multirow{2}{*}{\textbf{Base sw.}} &
\multicolumn{4}{c}{\textbf{Performance indicators (\%)}} \\
\cmidrule(lr){5-8}
& & & &
$\boldsymbol{\rho^{\mathrm{up}}}$ &
$\boldsymbol{\rho^{\mathrm{loc}}}$ &
$\boldsymbol{L^{\mathrm{peak}}}$ &
\textbf{DORI} \\
\midrule
G3-C1 & 1 per season / 288 & 33--66, 51--57, 10--55 & 50--51, 54--55 & 1.45 & 153.5 & 10.42 & 93.75 \\
G3-C1 & 1 per month / 864  & 33--66, 31--43, 15--65 & --             & 1.86 & 157.2 & 10.69 & 96.92 \\
G3-C1 & 2 per month / 1728 & 33--66, 31--43, 15--65 & --             & 1.71 & 155.2 & 10.69 & 96.96 \\
\midrule
G3-C2 & 1 per season / 288 & 33--66, 31--43, 15--65 & --             & 0.00 & 161.0 & 10.70 & 97.39 \\
G3-C2 & 1 per month / 864  & 33--66, 31--43, 15--65 & --             & 0.00 & 166.9 & 10.70 & 97.38 \\
G3-C2 & 2 per month / 1728 & 33--66, 31--43, 15--65 & --             & 0.00 & 167.2 & 10.70 & 97.38 \\
\bottomrule
\end{tabular*}
\end{table}

Table~\ref{tab:result_validation_scenarios} evaluates the fixed topology and investment decisions on the unseen Top-4 to Top-10 high-risk scenarios. For the PV/BESS-based plan (G1-C3), no line overload or load shedding occurs, and the upstream dependency and local supply ratio remain close to their planning values. However, each validation scenario still contains 21--26 hours below 0.95~p.u., with a worst-case minimum voltage of 0.927~p.u., which confirms the residual undervoltage risk identified during planning. In contrast, both BIO/H$_2$-enabled plans satisfy all voltage and loading limits in every validation scenario, with a worst-case minimum voltage of at least 0.965~p.u., peak line loading below 28\%, and upstream dependency of about 1\% or lower. These results indicate that the expansion decisions obtained from the retained planning scenarios transfer to previously unseen stressed conditions, and that dispatchable local resources are required to remove the residual voltage risk of PV/BESS-based plans.

\begin{table}[t]
\centering
\caption{Out-of-sample validation on unseen high-risk scenarios}
\label{tab:result_validation_scenarios}
\small
\setlength{\tabcolsep}{4.0pt}
\renewcommand{\arraystretch}{1.12}

\begin{tabular*}{\linewidth}{@{\extracolsep{\fill}}llrrrrrr@{}}
\toprule
\textbf{Plan} &
\textbf{Validation (ID)} &
$\boldsymbol{\bar{\rho}^{\mathrm{grid}}}$ (\%) &
$\boldsymbol{\bar{\rho}^{\mathrm{loc}}}$ (\%) &
$\boldsymbol{V^{\min}}$ (p.u.) &
$\boldsymbol{H^{\mathrm{V}}}$ (h) &
$\boldsymbol{L^{\mathrm{peak}}}$ (\%) &
$\boldsymbol{H^{\mathrm{O}}}$ (h) \\
\midrule
G1-C3 & Top-4 (78) & 68.6 & 35.9 & 0.937 & 24 & 31.1 & 0 \\
G1-C3 & Top-6 (28) & 67.1 & 36.8 & 0.929 & 26 & 32.7 & 0 \\
G1-C3 & Top-8 (8)  & 65.2 & 39.5 & 0.927 & 21 & 34.0 & 0 \\
G1-C3 & Mean/worst & 67.0 & 37.4 & 0.927 & 26 & 34.0 & 0 \\
\midrule
G3-C1 & Mean/worst (Top-4--10) & 1.06 & 154.2 & 0.973 & 0 & 26.1 & 0 \\
G3-C2 & Mean/worst (Top-4--10) & 0.04 & 160.4 & 0.965 & 0 & 27.6 & 0 \\
\bottomrule
\end{tabular*}
\vspace{0.5mm}
\parbox{\linewidth}{\footnotesize Each validation scenario comprises 288 hourly operating points. $H^{\mathrm{V}}$ and $H^{\mathrm{O}}$: hours with voltage below 0.95~p.u. and with line overload. The BIO and BIO+H$_2$ plans are validated on the Top-4 to Top-10 scenarios of their respective scenario sets.}
\end{table}

\begin{figure}
\centering
\includegraphics[width=0.99\linewidth]{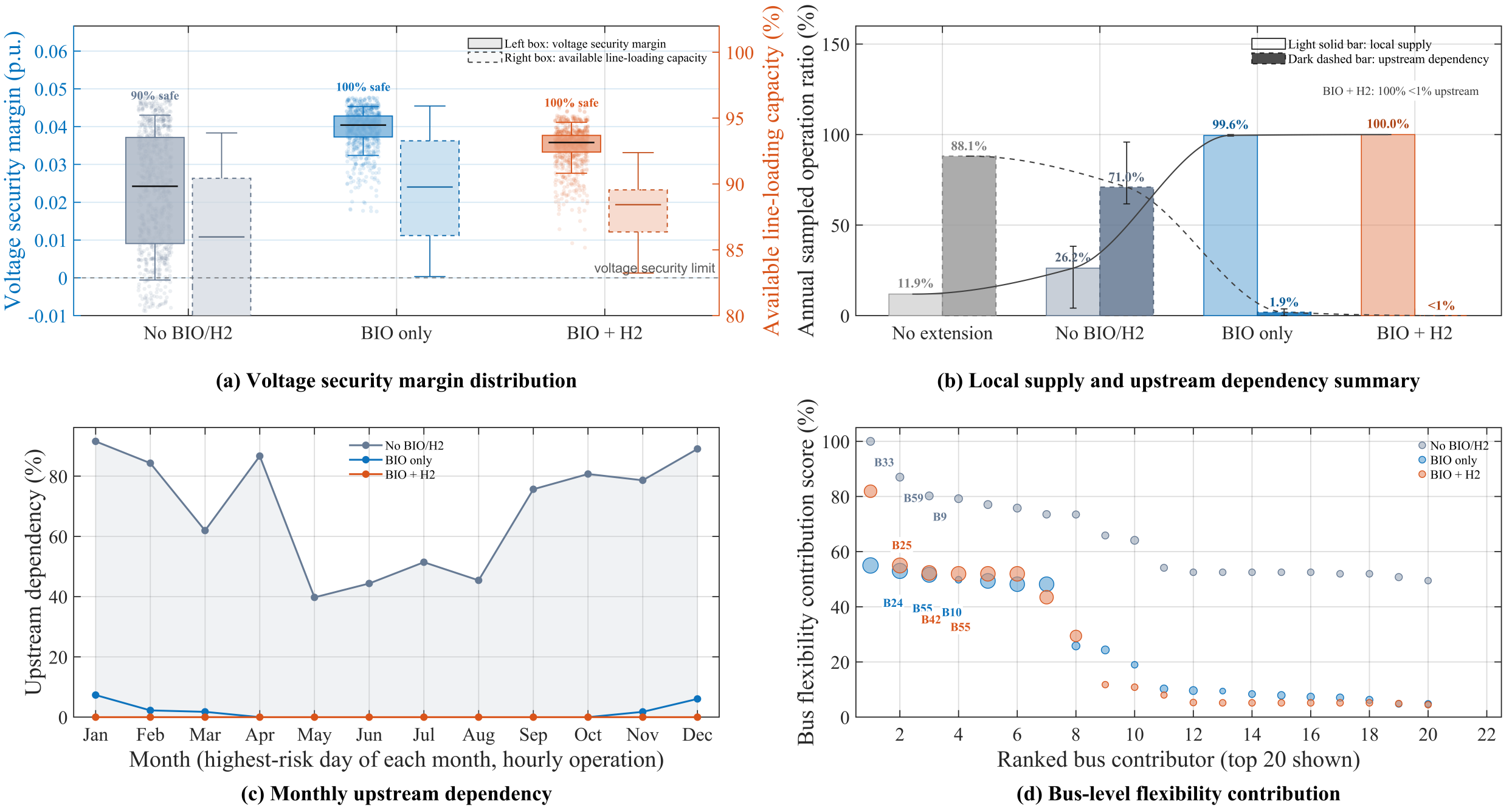}
\vspace{0.2cm}
\caption{Operational security and flexibility: (a) voltage and loading margins; (b) local supply and upstream dependency; (c) monthly upstream dependency over the highest-risk day of each month; (d) major bus level flexibility contributors.}
\label{fig7}
\vspace{-0.3cm}
\end{figure}

\begin{figure}
\centering
\includegraphics[width=0.8\linewidth]{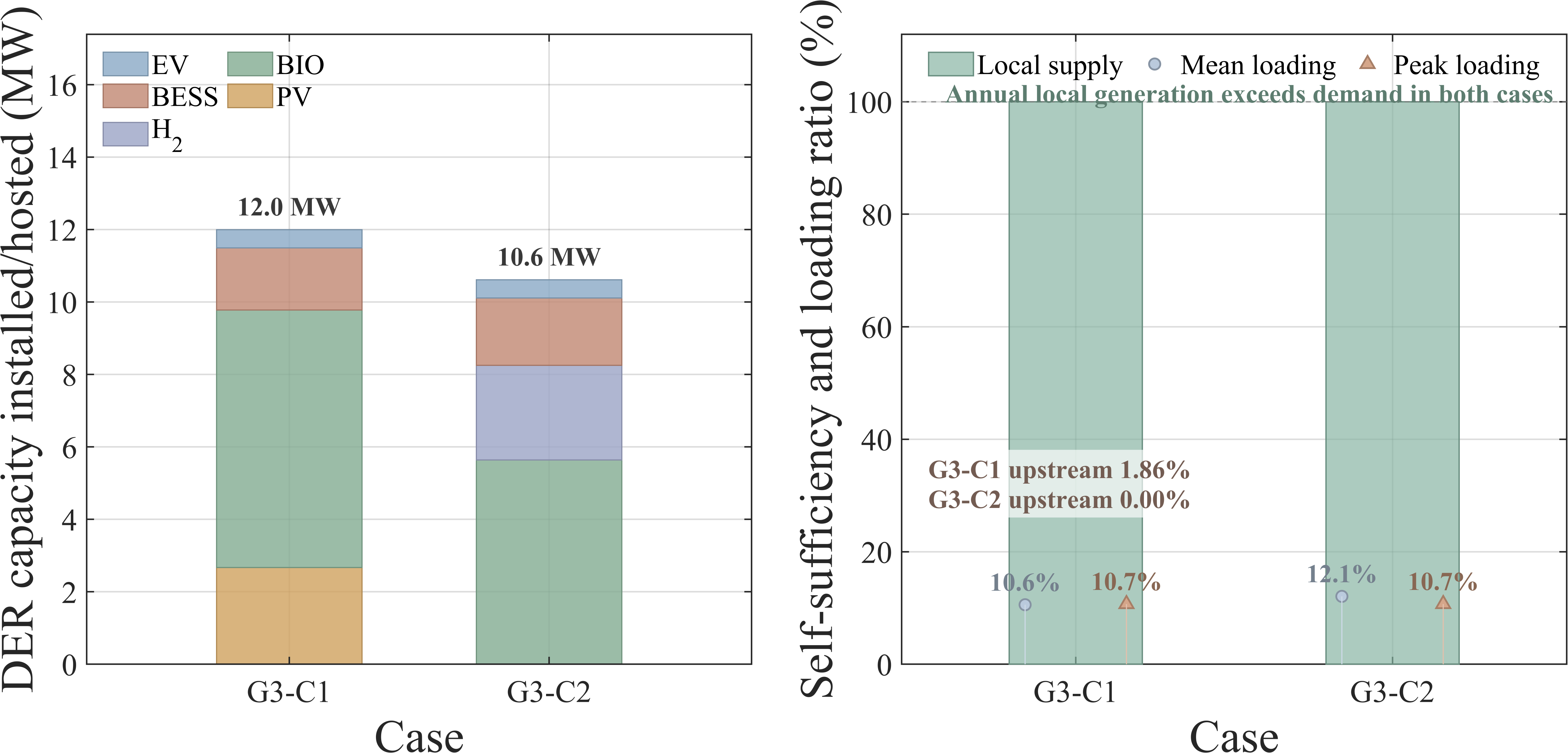}
\caption{Installed resources and self-sufficiency of the BIO only and BIO+H$_2$ configurations.}
\label{fig8}
\vspace{-0.5cm}
\end{figure}

Fig.~\ref{fig7} evaluates the operational security and flexibility of the planning cases. Without BIO/H$_2$, about 90\% of the operating points keep a positive voltage security margin, whereas both BIO/H$_2$-enabled cases maintain positive margins at all operating points together with ample line-loading capacity. The upstream dependency decreases from 88.1\% without expansion to 71.0\% with PV/BESS, and to 1.86\% and 0\% with BIO and BIO+H$_2$, respectively. The monthly profiles show that the PV/BESS-based plan remains strongly seasonal, with upstream dependency above 60\% from September to April and between 40\% and 52\% from May to August. The residual imports of the BIO only case occur mainly in the winter months, peaking in January and December, and hydrogen-to-power eliminates them throughout the year. At the bus level, enabling BIO/H$_2$ redistributes flexibility contributions across the network, indicating that these resources improve both the aggregate supply balance and the spatial provision of operational flexibility. Fig.~\ref{fig8} further compares the two dispatchable configurations. The BIO only case installs 12.0~MW of PV, bioenergy, BESS, and hosted EV capacity, whereas the BIO+H$_2$ case requires a lower total capacity of 10.6~MW by replacing new PV with hydrogen-to-power. In both cases, annual local generation exceeds demand and the mean line loading remains between 10\% and 13\%, indicating that the improved self-sufficiency does not increase network stress.

\section{Conclusion}
\label{conclusion}

This paper proposed a self-reliance oriented expansion planning framework for multi-energy distribution networks under AI control. By translating AI control residual risks into planning-compatible margins and reserves, retaining planning-critical scenarios together with their highest-risk operating days, and co-optimizing topology and local multi-energy resources through a two-stage MISOCP under strictly radial operation, the framework links AI-controlled operation with infrastructure investment. Case studies on a modified double IEEE 33-bus system show that topology--DER co-planning reduces upstream grid dependency from 88.1\% to 71.0\% and the aggregated voltage violation by 91\%, with the deepest undervoltage reduced by about 29\%, while embedding AI control residual risk reserves does not increase the required investment. With dispatchable bioenergy and hydrogen-to-power, upstream dependency falls below 2\% and full self-sufficiency is achieved, and the resulting plans satisfy all voltage and loading limits under unseen high-risk scenarios, whereas PV/BESS-based expansion retains residual undervoltage.

These results indicate that, under radial operation, firm local resources rather than reconfiguration determine the achievable self-reliance. Closing a new tie line requires opening a sectionalizing switch, so the new tie lines mainly serve as normally open backup paths that strengthen inter-feeder support and restoration capability. PV/BESS expansion improves voltage security but is constrained by the admissible PV sites and by its strong seasonal profile, with upstream dependency remaining above 60\% from September to April, which explains the residual undervoltage of 21--26 hours per unseen scenario. Hydrogen-to-power, in contrast, replaces new PV in the optimal portfolio because its firm output covers the winter periods in which bioenergy alone still requires imports. The AI control residual risk reserves act as a consistent security representation without introducing investment conservatism, and the temporal representation mainly affects switching decisions rather than resource sizing. The learned objective weights shift the planning emphasis towards network flexibility, increasing the number of sectionalizing switches from one to three and the flexibility score from 19.5 to 27.8 on the reduced horizon, but they yield the same investment as equal weights over the full horizon. Accordingly, the main benefit of the AI-based components lies in identifying the planning-critical operating conditions under which investments are evaluated, as confirmed by the consistent out-of-sample performance of the resulting plans.

Future work will integrate the expanded network with a digital twin of the distribution system, in which AI control agents and communication delays are co-simulated with network operation, to validate the planned portfolio under realistic distributed operation and to calibrate the residual risk models against observed agent behavior. The feasibility of distributed algorithms will also be examined with increasing numbers of controllable assets and agents. In addition, the model will be extended to multi-year staged investment, intertemporal hydrogen storage, and unbalanced multi-phase networks.

\appendix

\numberwithin{equation}{section}

\section{Learning-Assisted Risk Evaluation for Scenario Prioritization}
\label{app:learning}

This appendix provides the learning architecture, analytical risk evaluator, and training objective supporting the scenario prioritization procedure in Section~\ref{subsec2.2}. The framework extracts risk-related temporal features from historical and generated multi-energy scenarios and produces the intermediate signals required for scenario evaluation and planning preference adaptation.

Fig.~\ref{fig2} illustrates the learning-assisted risk evaluation framework used to support scenario prioritization. To reduce transformer input size, each day is compressed into a physics-informed token preserving key operational features. For scenario $s$, the annual trajectory is represented as $\mathbf{Z}_{s}=[\mathbf{z}_{s,1},\mathbf{z}_{s,2},\ldots,\mathbf{z}_{s,365}]$, where $\mathbf{z}_{s,d}$ captures daily net load, ramping, peak, uncertainty, DER related, and peak hour features. A raw token option using original 24 hour profiles is retained for ablation.

The Transformer encoder maps the historical and future scenario tokens into scenario specific monthly objective weights:
\begin{equation}
\label{eq15}
\boldsymbol{\omega}_{s,m}=
\mathrm{softmax}
\left(g_{\theta}\left[
\mathrm{Enc}_{\theta}(\mathbf{Z}^{hist}),
\mathrm{Enc}_{\theta}(\mathbf{Z}_{s})
\right]_{m}
\right),
\end{equation}
where $\mathrm{Enc}_{\theta}(\cdot)$ denotes the Transformer encoder, $g_{\theta}(\cdot)$ is the output mapping layer, and $m$ is the month index. The resulting weight vector is:
\begin{equation}
\label{eq16}
\boldsymbol{\omega}_{s,m}=
\left[
\omega^{tie}_{s,m},
\omega^{base}_{s,m},
\omega^{ope}_{s,m},
\omega^{load}_{s,m},
\omega^{flex}_{s,m}
\right],
\end{equation}
where the five entries correspond to tie line investment, base line switch investment, operation cost, loading stress, and topology flexibility, respectively. For each $t$, the planning weight is assigned according to its corresponding month.

To avoid embedding full power flow calculation in the training loop, a differentiable analytical evaluator is introduced to approximate operational stress. The local demand and effective local supply are defined as:
\begin{align}
\label{eq17}
D_{s,t} &= p^\mathrm{L}_{s,t} + p^\mathrm{EV}_{s,t} + p^\mathrm{HP}_{s,t} + p^{\mathrm{B,ch}}_{s,t} + p^\mathrm{H2}_{s,t}, \\
\label{eq18}
S^\mathrm{loc}_{s,t} &= \widetilde{p}^\mathrm{PV}_{s,t} + \widetilde{p}^\mathrm{BIO}_{s,t} + \widetilde{p}^{\mathrm{H2,pow}}_{s,t}.
\end{align}

where a tilde denotes the component availability after the relevant uncertainty derating. Accordingly, the local balancing mismatch and loading stress proxy are calculated as:
\begin{align}
\label{eq19}
R^\mathrm{bal}_{s,t} &= |D_{s,t} - S^\mathrm{loc}_{s,t}|, \\
\label{eq20}
R^\mathrm{load}_{s,t} &= \frac{[D_{s,t} - S^\mathrm{loc}_{s,t}]_{+}}{C + \varepsilon}
\end{align}
where $C$ is a proxy capacity and $\varepsilon$ is a small positive constant for numerical stability. 

The weighted fitness used for risk evaluation is formulated as:

\begin{equation}
\label{eq21}
\begin{aligned}
f_{s,t}=&\;
\omega^\mathrm{tie}_{s,t}J^{tie}_{s,t}
+\omega^\mathrm{base}_{s,t}J^\mathrm{base}_{s,t}
+\omega^\mathrm{ope}_{s,t}J^\mathrm{ope}_{s,t} +\omega^\mathrm{load}_{s,t}J^\mathrm{load}_{s,t}
-\omega^\mathrm{flex}_{s,t}J^\mathrm{flex}_{s,t}
+\Phi_{s,t},
\end{aligned}
\end{equation}
where $J^\mathrm{tie}_{s,t}$, $J^\mathrm{base}_{s,t}$, $J^\mathrm{ope}_{s,t}$, $J^\mathrm{load}_{s,t}$, and $J^\mathrm{flex}_{s,t}$ are analytical proxies for expansion need, reinforcement need, operating cost, loading stress, and flexibility value, respectively. The penalty term $\Phi_{s,t}$ increases with local balance mismatch, topology stress, and overload risk. A temperature scaled sigmoid function maps $f_{s,t}$ to the instability probability $p^{unst}_{s,t}$.
The training loss $\mathcal{L}$ combines instability, robustness, entropy, dependency, adequacy, BESS coverage, hydrogen coverage, and seasonal coverage, as formulated by:
\begin{equation}
\label{eq22}
\begin{aligned}
\mathcal{L}=&\;
\lambda_{1}\mathcal{L}_\mathrm{unst}
+\lambda_{2}\mathcal{L}_\mathrm{rob}
+\lambda_{3}\mathcal{L}_\mathrm{ent}
+\lambda_{4}\mathcal{L}_\mathrm{dep} +\lambda_{5}\mathcal{L}_\mathrm{adeq}
+\lambda_{6}\mathcal{L}_\mathrm{BESS}
+\lambda_{7}\mathcal{L}_\mathrm{H2}
+\lambda_{8}\mathcal{L}_\mathrm{season}.
\end{aligned}
\end{equation}

\section{Standard Network, Device, and Cost Formulations}
\label{app:operation}

The main text presents the planning architecture and the constraints that express topology flexibility, AI related security headroom, and self-reliance. For reproducibility, the remaining network, device, and cost equations used in the MISOCP are collected below.

\subsection{Topology implementation constraints}

The binary variable $y_e$ indicates whether candidate tie line $e\in\mathcal{E}^{c}$ is constructed, and the line status variable $z_{e,t}$ indicates whether line $e$ is closed at time $t$. A candidate tie line can be energized only after construction, i.e., $z_{e,t}\leq$ $y_e$. The total number of new tie lines and the number of candidate tie lines incident to each bus are constrained by \eqref{eq27} and \eqref{eq28}.
\begin{align}
\label{eq27}
\sum_{e\in\mathcal{E}^{c}} y_e & = N^\mathrm{tie}, \\
\label{eq28}
\sum_{e\in\mathcal{E}^{c}:i\in e} y_e &\le K_i, \quad \forall i\in\mathcal{N}.
\end{align}

Sectionalizing switches may be installed on original branches to convert selected feeder branches into controllable switching cabinets, where $s^\mathrm{b}_e$ indicates whether original branch $e$ receives a new controllable switch:
\begin{align}
\label{eq29}
& z_{e,t} \ge 1-s^\mathrm{b}_e, \quad \forall e\in\mathcal{E}^{0},\; t\in\mathcal{T}, \\
\label{eq30}
& \sum_{e\in\mathcal{E}^{0}} s^\mathrm{b}_e \le N^\mathrm{base}.
\end{align}

Radial operation is enforced at every operating point by a spanning-forest formulation. The number of closed branches equals the number of non-root buses, and a fictitious single-commodity flow $f_{e,t}$ is supplied by the root buses and consumed at one unit per non-root bus:
\begin{align}
\sum_{e\in\mathcal{E}^{II}} z_{e,t} &= |\mathcal{N}|-|\mathcal{R}|, \\
|f_{e,t}| &\le \left(|\mathcal{N}|-|\mathcal{R}|\right) z_{e,t}, \\
\sum_{e:j\rightarrow i} f_{e,t}-\sum_{e:i\rightarrow j} f_{e,t} &= 1, \quad \forall i\in\mathcal{N}\setminus\mathcal{R}.
\end{align}
These constraints ensure that each bus is connected to exactly one root bus, which excludes both closed loops and the paralleling of substations. Cycle cuts on the fundamental cycles created by tie lines, $\sum_{e\in\mathcal{C}}z_{e,t}\le|\mathcal{C}|-1$, are retained as valid inequalities.

\subsection{Network operating equations}

The Stage-II operational edge set, denoted by \(\mathcal{E}^{II}\), is formed by augmenting $\mathcal{E}^{0}$ with the screened and expanded edge sets. For each bus $i$ and time interval $t$, the active power and reactive power balance are:
\begin{align}
\label{eq34}
\sum_{e:j\rightarrow i}P_{e,t}
-\sum_{e:i\rightarrow j}P_{e,t}
+P^\mathrm{slack}_{i,t}=&p^\mathrm{L,eff}_{i,t}
-p^\mathrm{G,eff}_{i,t} +p^\mathrm{spill}_{i,t}
-p^\mathrm{shed}_{i,t}.
\end{align}
\begin{equation}
p^{\mathrm{L,eff}}_{i,t}
=
p^{\mathrm{L}}_{i,t}
+p^{\mathrm{EV,0}}_{i,t}
+p^{\mathrm{HP}}_{i,t}
+p^{\mathrm{B0,ch}}_{i,t}
+p^{\mathrm{EV,new}}_{i,t}
+p^{\mathrm{B,new,ch}}_{i,t}
+z_{\alpha}\Omega^{\mathrm{L}}_{i,t},
\end{equation}
\begin{equation}
\label{eq35}
\sum_{e:j\rightarrow i}Q_{e,t}
-\sum_{e:i\rightarrow j}Q_{e,t}
+Q^\mathrm{slack}_{i,t}=\widehat q^{L}_{i,t}-q^\mathrm{shed}_{i,t}-q^\mathrm{DER}_{i,t}.
\end{equation}
\begin{equation}
\widehat q^{L}_{i,t}
=
\kappa^{Q}_{i}
\left(
p^{\mathrm{L}}_{i,t}
+p^{\mathrm{EV,0}}_{i,t}
+p^{\mathrm{HP}}_{i,t}
+p^{\mathrm{B0,ch}}_{i,t}
+z_{\alpha}\Omega^{\mathrm{L}}_{i,t}
\right).
\end{equation}


Active and reactive load shedding are excluded in the main planning case, i.e., $\sum_{i\in\mathcal{N}}\sum_{t\in\mathcal{T}}p^\mathrm{shed}_{i,t}=0$ and $\sum_{i\in\mathcal{N}}\sum_{t\in\mathcal{T}}q^\mathrm{shed}_{i,t}=0$. Additional EV hosting and new BESS charging are modeled at unity power factor and therefore affect only the active power balance. Reactive DER support $q^\mathrm{DER}_{i,t}$ satisfies $-\kappa_Q \bar p^\mathrm{inv}_{i,t} \le q^\mathrm{DER}_{i,t} \le \kappa_Q \bar p^\mathrm{inv}_{i,t}$, where $\bar p^\mathrm{inv}_{i,t}$ is the local inverter like DER capacity and $\kappa_Q$ is the reactive support ratio. Only root buses can exchange power with the upstream grid.
\begin{align}
\label{eq36}
& P^\mathrm{slack}_{i,t} = 0, \quad Q^\mathrm{slack}_{i,t} = 0, \quad \forall i\in\mathcal{N}\setminus\mathcal{R}, \\
\label{eq37}
& P^\mathrm{imp}_{r,t} \ge P^\mathrm{slack}_{r,t}, \quad \forall r\in\mathcal{R}.
\end{align}

The root bus voltages are fixed as 1 $p.u.$. The voltage equation follows the linearized DistFlow model \cite{11230858}: 
\begin{equation}
\label{eq38}
-M(1-z_{e,t}) \le v_{j,t}-v_{i,t}+2(r_eP_{e,t}+x_eQ_{e,t}) \le
M(1-z_{e,t}).
\end{equation}

The voltage drop across each branch is represented by the linearized DistFlow equation in \eqref{eq38}. Its uncertainty adjusted apparent power rating is enforced by the second order cone constraint \eqref{eq43}.

\subsection{DER and storage constraints}

In Stage II, the screened topology is co-optimised with DER siting/sizing, BESS operation, inverter reactive support, upstream import, renewable spillage, and local balancing slack variables under security and self-reliance constraints.

PV expansion is continuously bounded by the bus specific rooftop potential:
\begin{equation}
0 \le p^{\mathrm{PV,cap}}_{i} \le \bar p^{\mathrm{PV}}_{i}.
\end{equation}

For $r\in\{\mathrm{EV,BIO,H_2,B}\}$, siting and sizing decisions satisfy:
\begin{align}
0 \le p^{r,\mathrm{cap}}_{i} &\le \bar p^{r}_{i}u^{r}_{i}, \quad u^{r}_{i}\in\{0,1\}, \\
\sum_{i\in\mathcal{N}}u^{r}_{i} &\le N^{r,\mathrm{max}}.
\end{align}

For rooftop PV and batteries, the bus level potential is heterogeneous and eligibility constrained by:
\begin{align}
\bar p^\mathrm{PV}_{i} &= \chi^\mathrm{PV}_{i}\tilde p^\mathrm{PV}_{i}, \quad \tilde p^\mathrm{PV}_{i}\in[\underline p^\mathrm{PV},\overline p^\mathrm{PV}], \\
\bar p^\mathrm{B}_{i} &= \chi^\mathrm{B}_{i}\tilde p^\mathrm{B}_{i}, \quad \tilde p^\mathrm{B}_{i}\in[\underline p^\mathrm{B},\overline p^\mathrm{B}],
\end{align}
where $\chi^\mathrm{PV}_{i}$ and $\chi^\mathrm{B}_{i}$ are binary eligibility indicators. PV, bioenergy, hydrogen, and BESS contribute to local supply:
\begin{align}
p^\mathrm{DER,new}_{i,t}
=&a^\mathrm{PV}_{t}p^\mathrm{PV,cap}_{i}
+a^\mathrm{BIO}p^\mathrm{BIO,cap}_{i} \nonumber +a^\mathrm{H2}p^\mathrm{H2,cap}_{i}
+p^\mathrm{B,new,dis}_{i,t}.
\end{align}

EV expansion is represented as controllable demand:
\begin{equation}
p^\mathrm{EV,new}_{i,t}=\mu^\mathrm{EV}p^\mathrm{EV,cap}_{i},
\end{equation}
where $\mu^\mathrm{EV}$ is the utilization factor converting installed EV hosting capacity into additional EV demand.

New BESS charging and discharging are bounded by the installed BESS power capacity $p^\mathrm{B,cap}_{i}$. The state of charge evolves chronologically within each representative day with $\Delta t=1$~h:
\begin{align}
E^\mathrm{B}_{i,t} &= E^\mathrm{B}_{i,t-1} + \Delta t \left( \eta^\mathrm{ch}p^\mathrm{B,new,ch}_{i,t} - \frac{p^\mathrm{B,new,dis}_{i,t}}{\eta^\mathrm{dis}} \right), \\
0 &\le E^\mathrm{B}_{i,t} \le h^\mathrm{B}p^\mathrm{B,cap}_{i},
\end{align}
where $t-1$ denotes the preceding hour of the same representative day and $h^\mathrm{B}$ is the energy-to-power duration. Each day starts at 50\% of the energy capacity and must end with at least 50\%, so that no energy is shifted between non-consecutive representative days.

BESS power capacity and hydrogen-to-power conversion capacity are coupled to local renewable expansion:
\begin{align}
\sum_{i\in\mathcal{N}} p^\mathrm{B,cap}_{i} &\le \eta^\mathrm{cap}_\mathrm{B} \sum_{i\in\mathcal{N}} \left(p^\mathrm{PV,cap}_{i}+p^\mathrm{BIO,cap}_{i}\right), \\
\sum_{i\in\mathcal{N}} p^\mathrm{H2,cap}_{i} &\le \eta^\mathrm{cap}_\mathrm{H2} \sum_{i\in\mathcal{N}} \left(p^\mathrm{PV,cap}_{i}+p^\mathrm{BIO,cap}_{i}\right).
\end{align}
This capacity coupling represents coordinated renewable and hydrogen-to-power development; an intertemporal hydrogen inventory is not modeled in the Stage-II MISOCP.

\subsection{Cost, loading, and reward terms}

The objective weights enter the planning formulation only through the five designated objective terms. The planning horizon average weights multiply the tie line investment, sectionalizing switch investment, and topology flexibility terms in Eqs.~\eqref{eq26} and \eqref{eq59}, whereas the time dependent operation and loading weights are incorporated through \(C^\mathrm{ope}_{\omega}\) and \(C^\mathrm{load}_{\omega}\), respectively, with \(\omega^{j}_{t}=\omega^{j}_{s(t),m(t)}\), where \(s(t)\) and \(m(t)\) map each flattened planning interval \(t\) to its originating retained scenario and calendar month. The unweighted tie line, sectionalizing switch, and DER investment costs are:
\begin{align}
C^\mathrm{tie} &= c^\mathrm{tie}\sum_{e\in\mathcal{E}^\mathrm{scr}}y_e, \\
C^\mathrm{base} &= c^\mathrm{base}\sum_{e\in\mathcal{E}^{0}}s^{b}_e, \\
C^\mathrm{DER} &= \sum_{r}c^{r}\sum_{i\in\mathcal{N}}p^{r,\mathrm{cap}}_{i} + \sum_{r\in\{\mathrm{EV,BIO,H_2,B}\}}c^{r,\mathrm{fix}}\sum_{i\in\mathcal{N}}u^{r}_{i}.
\end{align}

The voltage deviation auxiliaries $d^{v,+}_{i,t}$ and $d^{v,-}_{i,t}$ satisfy:
\begin{equation}
v_{i,t}-1=d^{v,+}_{i,t}-d^{v,-}_{i,t},\qquad d^{v,+}_{i,t},d^{v,-}_{i,t}\ge0,
\end{equation}
so that $d^{v,+}_{i,t}+d^{v,-}_{i,t}=|v_{i,t}-1|$ at optimality. The time-dependent operation cost and its aggregated value are:
\begin{align}
C^\mathrm{ope}_{t}=&c^\mathrm{spill}\sum_{i\in\mathcal{N}}p^\mathrm{spill}_{i,t}+c^{v}\sum_{i\in\mathcal{N}}\left(d^{v,+}_{i,t}+d^{v,-}_{i,t}\right),\\
C^\mathrm{ope}_{\omega}=&\frac{1}{|\mathcal{T}|}\sum_{t\in\mathcal{T}}\omega^\mathrm{ope}_{t}C^\mathrm{ope}_{t}.
\end{align}

The upstream dependency and local balance penalties are $C^\mathrm{up}=c^\mathrm{up}\zeta^\mathrm{up}$ and $C^\mathrm{bal}=c^\mathrm{bal}\sum_{a,t}\zeta^\mathrm{bal}_{a,t}$, respectively. To model loading stress linearly, the auxiliary variable $\ell_{e,t}$ satisfies $\ell_{e,t}\ge P_{e,t}$ and $\ell_{e,t}\ge-P_{e,t}$. The average and peak loading indicators are:
\begin{align}
L^\mathrm{avg} &= \frac{100}{|\mathcal{E}^{0}|\,|\mathcal{T}|} \sum_{e\in\mathcal{E}^{0}}\sum_{t\in\mathcal{T}} \omega^\mathrm{load}_{t} \frac{\ell_{e,t}}{\bar S_e},\\
L^\mathrm{peak} &\ge 100\frac{\ell_{e,t}}{\bar S_e}, \quad \forall e\in\mathcal{E}^{0},\;t\in\mathcal{T}, \\
C^\mathrm{load}_{\omega} &= c^\mathrm{load}L^\mathrm{avg}, \\
C^\mathrm{peak} &= c^\mathrm{peak}L^\mathrm{peak}.
\end{align}

The hosting and flexibility rewards are calculated as:
\begin{align}
R^\mathrm{host} &= r^\mathrm{EV}\sum_{i\in\mathcal{N}}p^\mathrm{EV,cap}_{i} + r^{B}\sum_{i\in\mathcal{N}}p^\mathrm{B,cap}_{i}, \\
R^\mathrm{flex} &= c^\mathrm{flex}\sum_{e\in\mathcal{E}^\mathrm{scr}}y_e\Pi_e.
\end{align}

The proposed model maps scenario dependent planning preferences into topology and DER expansion decisions, with Stage~I forming a compact candidate set and Stage~II finalizing the operation constrained expansion plan.

\section*{Declaration of generative AI and AI-assisted technologies in the writing process}
During the preparation of this work, the authors used ChatGPT (OpenAI) and Claude (Anthropic) to improve the language and readability of the manuscript and to assist in developing and debugging the simulation code. After using these tools, the authors reviewed and edited the content and verified the code and results as needed, and take full responsibility for the content of the publication.

\bibliographystyle{model1-num-names}
\bibliography{ref}

\end{document}